\documentclass[11pt,a4paper]{article}
\usepackage[T1]{fontenc}
\usepackage[utf8]{inputenc}
\usepackage[margin=22mm]{geometry}
\usepackage{lmodern}
\usepackage{amsmath,amssymb,bm,bbm}
\usepackage{graphicx,booktabs,tabularx,array}
\usepackage{xcolor,comment,listings,textcomp}
\usepackage{authblk}
\usepackage[numbers,sort&compress,super]{natbib}
\usepackage[hidelinks,hypertexnames=false]{hyperref}
\DeclareUnicodeCharacter{2011}{\mbox{-}}
\DeclareUnicodeCharacter{2010}{-}
\DeclareUnicodeCharacter{2022}{\textbullet}
\newcommand{\pkg}[1]{\texttt{#1}}
\newcommand{\code}[1]{\texttt{#1}}

\newcommand{\icirev}[1]{{#1}}
\let\bmsection\section
\title{Evaluating Survival Prediction Performance: A Tutorial Using the R Package \pkg{PAmeasures}}

\author[1]{Zian Zhuang}
\author[1]{Tong Zhu}
\author[2]{Wen Su}
\author[1]{Xiaowu Dai}
\author[1]{Gang Li\thanks{Corresponding author Gang Li. \href{mailto:vli@ucla.edu}{vli@ucla.edu}}}
\affil[1]{Department of Biostatistics, University of California at Los Angeles, CA, US}
\affil[2]{Department of Biostatistics, City University of Hong Kong, Hong Kong SAR}

\date{}
\begin{document}
\maketitle
\begin{abstract}
Evaluating prediction performance is essential for ensuring the reliability and clinical utility of survival models. {This can be done using a wide range of measures assessing different aspects of predictive performance, including discrimination, calibration, and overall prediction accuracy.} Although these metrics are well established, available implementations are often scattered across different software tools and lack a unified framework. Comprehensive performance evaluations for these metrics across varied settings are also lacking. In this tutorial, we review commonly used prediction accuracy measures, provide guidance on their interpretation, and illustrate their application with worked examples. We introduce the R package \pkg{PAmeasures}, providing implementations of these measures for right‑censored data, competing risks, and complex sampling designs such as case-cohort and nested case-control studies. {Through simulation studies, we examine how these measures respond to changes in predictive signal, model misspecification, censoring, sample size, and evaluation horizon, highlighting their complementary strengths and limitations in assessing prediction performance.} Detailed documentation is provided, including implementation guidance, function descriptions, input/output specifications, and sample code.
\end{abstract}

\section{Introduction}\label{sec3:intro}

{Prediction models for time-to-event outcomes are widely
used in biomedical research to estimate prognosis, stratify
individuals by risk, and support clinical decision-making.
Evaluating their predictive performance is essential before
such models are used in practice. However, evaluating
survival predictions presents unique challenges due to
right censoring, the time-dependent nature of prediction,
and more complex data structures, such as competing risks
and outcome-dependent sampling designs. To address these
challenges, a variety of performance measures have been
developed to assess different aspects of predictive
performance, with their appropriate use depending on the
prediction objective and data structure.}

{Performance measures for survival prediction models
can be broadly grouped into discrimination, calibration,
and overall prediction accuracy measures. Discrimination
measures, including various C-indices
\cite{harrell1982evaluating,uno2011c,pencina2004overall,
heagerty2005survival} and time-dependent AUC
\cite{heagerty2000time}, assess how well a model ranks
individuals by event risk. They are useful for risk
stratification but do not assess the accuracy of
predicted probabilities. Calibration measures assess
the agreement between predicted probabilities and
observed event frequencies
\cite{crowson2016assessing,austin2020graphical},
but do not account for the inherent variability of
the outcome. The Brier score measures mean squared prediction error
on the probability scale
\cite{brier1950verification,graf1999assessment},
but its magnitude depends on the outcome distribution,
requiring caution when comparing scores across different
outcomes, including those defined at different prediction
horizons. Various measures of explained
variation and related predictive performance have also
been developed
\cite{schemper2000predictive,lusa2007estimation,
stare2011measure}. In particular, the Li--Wang generalized $R^2$ framework
\cite{li2019prediction} consists of two complementary
measures: one primarily reflecting calibration and the
other quantifying the proportion of variation explained
by the calibrated predictions. Together, they provide
a comprehensive assessment of prediction accuracy,
with values close to one for both measures indicating
high predictive accuracy. These measures provide complementary
perspectives on predictive performance, as discussed
in detail in Section~\ref{sec:metrics_rc}.}

{A substantial literature has examined the evaluation
of survival prediction models, including the definitions,
interpretations, and limitations of various performance
measures
\cite{park2021review,hartman2023cindex,rahman2017review,
cabot2023evaluating,steyerberg2010assessing,
collins2024evaluation}.
Several R packages provide implementations of these
measures. For example, \pkg{survival}
\cite{survival-book}, \pkg{pec}
\cite{mogensen2012evaluating}, and \pkg{SurvMetrics}
\cite{zhou2023survmetrics} implement selected performance
measures, while \pkg{timeROC}
\cite{blanche2013estimating} and \pkg{survAUC} focus on
time-dependent discrimination. Despite these developments,
two important gaps remain. First, existing implementations
are distributed across multiple packages with different
interfaces and input requirements, making comprehensive
performance evaluation less convenient. Second, their
coverage of more complex survival settings is limited.
Although some packages provide selected measures for
competing risks, none of the other packages reviewed
offers all five measures considered here for competing-risk
data. Moreover, none provides these measures for
case-cohort or nested case-control designs.
Table~\ref{tab:metrics_combined} summarizes the
availability of these measures across packages.}

{To address these gaps, we introduce \pkg{PAmeasures}\cite{PAmeasures2026},
an R package that provides a unified framework for
evaluating survival prediction performance. Rather than
aiming to implement every measure available in the
literature, \pkg{PAmeasures} focuses on a selected set
of widely used measures, including the C-index,
time-dependent AUC, Brier score, and Integrated
Calibration Index (ICI). The package also includes
the recently developed Li--Wang generalized $R^2$
framework \cite{li2019prediction}, which combines a
measure of explained variation with a complementary
measure primarily reflecting calibration to provide
an overall assessment of prediction accuracy.
In addition to standard right-censored survival data,
\pkg{PAmeasures} supports more complex settings,
including competing risks and outcome-dependent
sampling designs such as case-cohort and nested
case-control studies. As summarized in
Table~\ref{tab:metrics_combined}, the package brings
together these measures across different data structures
and study designs. It adopts a modular structure that
separates prediction generation from performance
evaluation. Predictions can be obtained using built-in
functions or supplied from external models and
subsequently evaluated using a common set of functions.
This design facilitates consistent and reproducible
evaluation of survival prediction models across
different settings.}

{Our primary aim is to provide a practical tutorial on understanding,
computing, and interpreting the survival prediction performance
measures implemented in the R package \pkg{PAmeasures}.
We first review their definitions, assumptions, and interpretations. We then conduct simulation studies
under standard right-censored survival settings to
illustrate how these measures behave under varying
predictor effects, model specifications, censoring levels,
sample sizes, and evaluation horizons. Although these
simulations do not cover competing risks or complex
sampling designs, they provide useful insights into
the properties and complementary roles of the performance
measures implemented in \pkg{PAmeasures}. Finally, we use real-data examples to demonstrate how
\pkg{PAmeasures} facilitates model prediction,
performance evaluation, and visualization for
right-censored data, competing risks, and
case-cohort designs.}

The remainder of this paper is organized as follows. {Section~\ref{sec:metrics_rc} reviews prediction performance measures for right-censored survival data and presents illustrative simulations. Section~\ref{sec:metrics_cr_complex} discusses extensions to competing risks and complex sampling designs. Section~\ref{sec:imp and illu} describes the \pkg{PAmeasures} implementation and provides step-by-step real-data examples. The \pkg{PAmeasures} package (version 2.0.0) is available on CRAN at \url{https://CRAN.R-project.org/package=PAmeasures}. Supporting analysis code is available at \url{https://github.com/Larryzza/PAmeasures}.}

\section{Performance Metrics for Right-Censored Data}
\label{sec:metrics_rc}

{In this section, we review the prediction performance
measures implemented in \pkg{PAmeasures} for right-censored
survival data, including concordance indices, time-dependent
AUC, the Brier score, the Integrated Calibration Index
(ICI), and the Li--Wang generalized $R^2$ framework.
These measures address complementary aspects of predictive
performance, including discrimination, calibration,
and overall prediction accuracy.
For each measure, we present its definition, interpretation,
and estimation under right censoring, highlighting its
practical applications and limitations. We then use
simulation studies to illustrate how these measures
behave under different model specifications, censoring
levels, sample sizes, and evaluation horizons.}


\subsection[Concordance Indices]{{Concordance Indices}}
\label{sec:cindex}

{Concordance indices (C-indices) measure discrimination by
assessing whether individuals with higher predicted risks
tend to experience events earlier than those with lower
predicted risks. They summarize the agreement between
predicted risk rankings and observed event-time orderings
across comparable pairs of individuals. Several versions
of the C-index have been developed to accommodate
censoring and different evaluation horizons. Here, we
focus on Harrell's C-index and Uno's C-index, both
implemented in \pkg{PAmeasures}.}

\subsubsection{Harrell's C-index}

{Harrell's C-index \cite{harrell1982evaluating} is defined
as the proportion of concordant pairs among all comparable
pairs of individuals:}
\begin{equation}
C_{\mathrm{Harrell}}
=
\frac{\text{Number of concordant pairs}}
{\text{Number of comparable pairs}}.
\end{equation}
{A pair is considered comparable if the individual with
the shorter observed follow-up time experiences the event.
The pair is concordant if that individual also has a higher
predicted risk score. Thus, Harrell's C-index quantifies
how well the predicted risk rankings agree with the
observed ordering of event times.}

{Let $T_i$ and $C_i$ denote the event and censoring times
for individual $i$, respectively, and define
$Y_i=\min(T_i,C_i)$ and
$\delta_i=I(T_i\leq C_i)$. Let $\hat{\eta}_i$ denote the
predicted risk score, with larger values indicating
higher risk. Harrell's C-index can be estimated by}
\begin{equation}
\widehat C_{\mathrm{Harrell}}
=
\frac{
\sum_{i\neq j}
\delta_i I(Y_i<Y_j)
I(\hat{\eta}_i>\hat{\eta}_j)
}{
\sum_{i\neq j}
\delta_i I(Y_i<Y_j)
}.
\end{equation}

{A value of 1 indicates perfect concordance, whereas
0.5 corresponds to discrimination no better than
random ranking. Values below 0.5 indicate that the
predicted risk ordering tends to be reversed.}

{Harrell's C-index is intuitive and widely used.
However, as noted by Uno et al. \cite{uno2011c},
its population target depends on the censoring
distribution. Consequently, the same prediction model
may yield different C-index values across studies
with different censoring patterns, even when its
underlying discriminatory ability is unchanged.}

\subsubsection{Uno's C-index}

{To address the dependence of Harrell's C-index on
the censoring distribution, Uno et al. \cite{uno2011c}
proposed an inverse probability of censoring weighted
(IPCW) estimator of concordance. The target measure
is the probability that, among two individuals with
ordered event times, the individual experiencing the
earlier event has a higher predicted risk, provided
that the earlier event occurs before a prespecified
time horizon $\tau$:}
\begin{equation}
C_{\mathrm{Uno}}(\tau)
=
P\left(
\eta_i>\eta_j
\mid
T_i<T_j,\ T_i<\tau
\right).
\end{equation}

{Uno's estimator adjusts for censoring by weighting
comparable pairs according to their probability of
remaining uncensored:}
\begin{equation}
\widehat C_{\mathrm{Uno}}(\tau)
=
\frac{
\sum_{i\neq j}
\frac{\delta_i}{\widehat G(Y_i)^2}
I(Y_i<Y_j,\ Y_i<\tau)
I(\hat{\eta}_i>\hat{\eta}_j)
}{
\sum_{i\neq j}
\frac{\delta_i}{\widehat G(Y_i)^2}
I(Y_i<Y_j,\ Y_i<\tau)
},
\end{equation}
{where $\widehat G(t)$ denotes the Kaplan--Meier
estimate of the censoring survival function.}

{Under independent censoring, Uno's estimator
consistently estimates a concordance probability
that does not depend on the censoring distribution
\cite{uno2011c}. However, the estimator may be biased
when censoring depends on covariates associated with
the event time, and its estimates may become unstable
under heavy censoring. The time horizon $\tau$
specifies the period of interest and should be chosen
based on the prediction objective and available
follow-up. As with Harrell's C-index, values near 1
indicate strong discrimination, whereas values near
0.5 indicate little ability to distinguish individuals
by their event-time ordering.}

\medskip
\noindent\textbf{Practical Considerations and Limitations.}
{Harrell's and Uno's C-indices both assess
discrimination through risk ranking, but differ
in their treatment of censoring. Harrell's C-index
is straightforward to compute and interpret,
whereas Uno's C-index removes dependence on the
censoring distribution. Neither measure
assesses the accuracy of predicted survival
probabilities, and both are invariant to strictly
increasing transformations of the event time.
\pkg{PAmeasures} implements both measures to
support discrimination assessment in right-censored
survival data.}

\subsection[Time-dependent AUC]{{Time-dependent AUC}}

{The time-dependent area under the receiver operating
characteristic curve (AUC) extends the conventional AUC
for binary outcomes to survival data
\cite{heagerty2000time}. Unlike the C-index, which
summarizes concordance over an interval of event times,
the time-dependent AUC evaluates discrimination at a
specified time $t$. Under the cumulative/dynamic
definition, individuals who experience the event by
time $t$ are considered cases, while those who remain
event-free beyond $t$ are controls. The corresponding
AUC is defined as}
\[
\mathrm{AUC}(t)
=
P(\eta_i>\eta_j\mid T_i\leq t,\;T_j>t),
\]
{where $\eta_i$ denotes a risk score, with larger
values indicating higher risk.}

{For a risk-score threshold $c$, the time-dependent
true-positive rate (TPR) and true-negative rate (TNR)
are defined as}
\[
\mathrm{TPR}(c,t)
=
P(\eta>c\mid T\leq t),
\qquad
\mathrm{TNR}(c,t)
=
P(\eta\leq c\mid T>t).
\]
{The time-dependent ROC curve plots the TPR against
the false-positive rate
$\mathrm{FPR}(c,t)=1-\mathrm{TNR}(c,t)$
as the threshold varies. Its area is}
\[
\mathrm{AUC}(t)
=
\int_0^1 \mathrm{ROC}_t(p)\,dp,
\]
{where $p$ denotes the false-positive rate.
An AUC of 1 indicates perfect discrimination,
whereas an AUC of 0.5 indicates no overall
discrimination between cases and controls at time $t$.}

{Several methods have been developed to estimate
time-dependent AUC under right censoring, including
the Kaplan--Meier (KM) and nearest-neighbor estimation
(NNE) approaches of Heagerty et al.
\cite{heagerty2000time}, and the conditional-probability
weighting approach of Li, Greene, and Hu
\cite{li2018simple}. The KM approach is relatively
simple but may be affected by risk-score-dependent
censoring, whereas NNE accommodates such dependence
through local smoothing. The conditional-probability
weighting approach also accommodates risk-score-dependent
censoring and provides a closed-form AUC estimator,
with favorable estimation accuracy and relative
insensitivity to bandwidth selection reported in
simulation studies. We focus on this latter approach,
which is implemented in \pkg{PAmeasures}, and describe
its estimation procedure below.}

\subsubsection{{Conditional-probability weighting}}

{The conditional-probability weighting approach
estimates time-dependent ROC curves and AUC by
assigning each individual an estimated probability
of being a case at the evaluation time, based on
the observed follow-up information and the
conditional survival distribution. This approach
accounts for right censoring through these
estimated probabilities, as described below.}

{Let $Y_i=\min(T_i,C_i)$ denote the observed
follow-up time, $\delta_i=I(T_i\leq C_i)$ the event
indicator, and $\eta_i$ the risk score. Under
conditional independence of event and censoring
times given the risk score, the conditional
probability of experiencing the event by time $t$
is estimated by}
\[
\widehat W_i(t)
=
I(Y_i\leq t)
\left[
\delta_i+
(1-\delta_i)
\left\{
1-\frac{\widehat S(t\mid\eta_i)}
{\widehat S(Y_i\mid\eta_i)}
\right\}
\right],
\]
{where $\widehat S(u\mid\eta_i)$ is a locally
weighted Kaplan--Meier estimate of the conditional
survival function obtained by smoothing over
individuals with similar risk scores.}

{Thus, individuals with an observed event by
time $t$ receive a case probability of 1, those
observed beyond $t$ receive a case probability
of 0, and those censored before $t$ receive an
estimated probability between 0 and 1. Using
these probabilities, the time-dependent sensitivity
and specificity at threshold $c$ are estimated by}
\[
\widehat{\mathrm{TPR}}(c,t)
=
\frac{
\sum_{i=1}^n
\widehat W_i(t)I(\eta_i>c)
}{
\sum_{i=1}^n \widehat W_i(t)
},
\]
\[
\widehat{\mathrm{TNR}}(c,t)
=
\frac{
\sum_{i=1}^n
\{1-\widehat W_i(t)\}I(\eta_i\leq c)
}{
\sum_{i=1}^n \{1-\widehat W_i(t)\}
}.
\]

{The corresponding AUC can be estimated by
the weighted proportion of concordant case-control
pairs:}
\[
\widehat{\mathrm{AUC}}(t)
=
\frac{
\displaystyle\sum_{i=1}^{n}\sum_{j=1}^{n}
\widehat W_i(t)\{1-\widehat W_j(t)\}
\left[
I(\eta_i>\eta_j)
+\frac12 I(\eta_i=\eta_j)
\right]
}{
\displaystyle\sum_{i=1}^{n}\sum_{j=1}^{n}
\widehat W_i(t)\{1-\widehat W_j(t)\}
}.
\]
{The second term in the numerator assigns
half credit to tied risk scores. This
conditional-probability weighting approach is
used in \pkg{PAmeasures} for right-censored data
and is also adapted for competing risks and
outcome-dependent sampling designs, as discussed
in Section~\ref{sec:metrics_cr_complex}.}

\medskip
\noindent\textbf{Practical Considerations and Limitations.}
{Time-dependent AUC is particularly useful when
the goal is to assess risk discrimination at a
clinically relevant prediction horizon. It provides a time-specific assessment,
allowing discrimination to be examined at different
follow-up times. The conditional-probability weighting
approach can accommodate censoring that depends on
the risk score, provided that event and censoring
times are conditionally independent given the risk
score.}

{We also note that like other rank-based
discrimination measures, time-dependent AUC is invariant to strictly
increasing transformations of the event time and
therefore does not assess calibration or overall
prediction accuracy \cite{steyerberg2010assessing}.}

\subsection[Integrated Calibration Index]
{{Integrated Calibration Index}}
\label{sec:ici_rc}

{The Integrated Calibration Index (ICI)
provides a numerical summary of calibration by
measuring the agreement between predicted event
probabilities and observed event frequencies at
a specified time $t$ \cite{austin2020graphical}.
Let $p_i(t)=1-\widehat S(t\mid X_i)$ denote the
predicted event probability for individual $i$,
and define the calibration function
$c_t(p)=P(T\leq t\mid p_i(t)=p)$, representing
the observed event probability conditional on
the predicted risk. The population ICI and its
sample estimator are defined as}
\[
\mathrm{ICI}(t)
=
E\left[
\left|p_i(t)-c_t\{p_i(t)\}\right|
\right],
\]
\[
\widehat{\mathrm{ICI}}(t)
=
\frac{1}{n}\sum_{i=1}^n
\left|p_i(t)-\widehat c_t\{p_i(t)\}\right|.
\]

{Under right censoring, the calibration function
can be estimated using a Cox model with a restricted
cubic spline of the complementary log--log
transformed predicted risk
\cite{austin2020graphical}. The resulting fitted
survival probabilities at time $t$ are converted
to event probabilities to obtain
$\widehat c_t(p)$. The ICI ranges from 0 to 1,
with smaller values indicating better calibration
and zero corresponding to perfect calibration.
It averages calibration errors over the
distribution of predicted risks rather than
over follow-up time.}

\medskip
\noindent\textbf{Practical Considerations and Limitations.}
{ICI is particularly useful when the calibration
of absolute risk predictions is important, such as
when predicted risks are used to guide clinical
decisions. Unlike discrimination measures, ICI
assesses agreement between predicted and observed
risks rather than the ordering of individuals by
risk. However, it does not account for the inherent
variability of the outcome and therefore does not
provide a complete assessment of prediction accuracy.
In practice, ICI estimates depend on the method
used to estimate the calibration curve, sample size,
and censoring assumptions. Comparisons across
models should use the same evaluation horizon and
calibration estimation procedure.}

\subsection[Brier score]{{Brier score}}
{While the ICI focuses specifically on calibration,
the Brier score provides a broader assessment of
prediction accuracy by measuring the mean squared
difference between observed outcomes and predicted
probabilities \cite{brier1950verification,graf1999assessment}.
For survival outcomes, it evaluates the mean squared
prediction error at a specified time $t$, incorporating
both the accuracy of predicted survival probabilities
and the inherent variability of the outcome.
Let $Y_i(t)=I(T_i>t)$ denote the survival status
at time $t$, and let $\hat S_i(t)$ be the corresponding
predicted survival probability. The population
Brier score is defined as}
\[
BS(t)=E\left[\{Y_i(t)-\hat S_i(t)\}^2\right].
\]

{Under independent right censoring, the Brier
score can be estimated using inverse probability
of censoring weighting (IPCW) \cite{graf1999assessment}.
We focus on the conditional-probability weighting
approach implemented in \pkg{PAmeasures} for
right-censored data, with the estimator given by}
\[
\widehat{BS}(t)
=
\frac{1}{n}\sum_{i=1}^{n}
\left[
\widehat W_i(t)\{\widehat S_i(t)\}^{2}
+
\{1-\widehat W_i(t)\}\{1-\widehat S_i(t)\}^{2}
\right],
\]
{where $\widehat W_i(t)$ is the estimated
conditional case probability defined in the
time-dependent AUC section, under the same
conditional independent censoring assumption.}

{Lower Brier scores indicate better prediction
accuracy, with zero corresponding to perfect
predictions. Unlike the ICI, which focuses on
calibration, the Brier score also reflects the
inherent variability of the outcome. Consequently,
even a perfectly calibrated model generally has
a positive Brier score because individual outcomes
remain uncertain.}

\medskip
\noindent\textbf{Practical Considerations and Limitations.}
{The Brier score is useful for comparing prediction
models for the same outcome, particularly when
accurate absolute risk predictions are important.
However, its magnitude depends on the outcome
distribution, requiring caution when comparing
scores across different outcomes, including those
defined at different prediction horizons.
Furthermore, estimation may become unstable under
heavy censoring, particularly near the end of
follow-up \cite{gail2005criteria}.}

\subsection[Generalized R2 and its pseudo-R2 summary]{{Generalized $R^2$ and its pseudo-$R^2$ summary}}\label{sec: Li R2}

{The Li--Wang generalized $R^2$ framework \cite{li2019prediction} consists of two complementary measures: one indirectly assessing calibration through the potential improvement in prediction accuracy achievable by linear recalibration, and the other measuring the proportion of outcome variation explained by the calibrated predictions. Their product provides a scalar pseudo-$R^2$ summary of overall prediction accuracy. We first introduce the original framework for the entire time domain, followed by its time-restricted extensions \cite{zhuang2025time}.}

\subsubsection[Generalized R2 over the entire time domain]{{Generalized $R^2$ over the entire time domain}}\label{sec: Li R2 original}

{Let $F^*(t\mid X)$ denote a model-based predictive distribution for event time $T$, with predicted mean $\mu^*(X)=\int t\,dF^*(t\mid X)$. Its best linear correction is $\mu^{*(c)}(X)=a+b\mu^*(X)$, where $a$ and $b$ minimize the mean squared prediction error. Assuming the relevant moments and denominators are well defined, the population generalized $R^2$ is $\rho_G^2=(\rho^2,\lambda^2)$, where}
\begin{equation}\label{eq:liwang_components}
\rho^2=\frac{E\!\left[\{\mu^{*(c)}(X)-E(T)\}^2\right]}{\operatorname{var}(T)},
\qquad
\lambda^2=\frac{E\!\left[\{T-\mu^{*(c)}(X)\}^2\right]}{E\!\left[\{T-\mu^*(X)\}^2\right]}.
\end{equation}

{The component $\rho^2$ quantifies the proportion of
outcome variation explained by the linearly calibrated
predictions, whereas $\lambda^2$ indirectly assesses
calibration by measuring how much prediction error can
be reduced through linear recalibration. A value of
$\lambda^2$ near 1 indicates little potential improvement
from such correction, whereas smaller values indicate
greater potential improvement. The two components can be combined into a scalar pseudo-$R^2$
to provide a single summary of overall prediction accuracy, defined as}
\begin{equation}
\label{eq:pseudo_R2}
\rho_P^2 = \rho^2 \lambda^2.
\end{equation}
{Both components and their product lie in $[0,1]$
when well defined. High values of both components
indicate that the predictions explain substantial
outcome variation and require little linear
recalibration. When the predicted mean is correctly
specified, $\lambda^2=1$, and the pseudo-$R^2$
equals the nonparametric coefficient of determination
\cite{li2019prediction}.}

{Under independent right censoring, the two components can be estimated using inverse probability of censoring weighting (IPCW):}
\begin{equation}
R^2=
\frac{\sum_i w_i\left\{\widehat\mu^{*(wc)}(X_i)-\overline Y^{(w)}\right\}^2}
{\sum_i w_i\left\{Y_i-\overline Y^{(w)}\right\}^2},
\qquad
L^2=
\frac{\sum_i w_i\left\{Y_i-\widehat\mu^{*(wc)}(X_i)\right\}^2}
{\sum_i w_i\left\{Y_i-\widehat\mu^*(X_i)\right\}^2}.
\end{equation}
{Here $Y_i=\min(T_i,C_i)$ is the observed follow-up time, $\delta_i=I(T_i\le C_i)$ is the event indicator, and $w_i=\{\delta_i/\widehat G(Y_i-)\}/\sum_j\{\delta_j/\widehat G(Y_j-)\}$ are normalized IPCW weights, with $\widehat G$ estimating the censoring survival function and $\widehat G(Y_i-)$ denoting its left limit. Also, $\overline Y^{(w)}=\sum_i w_iY_i$, and $\widehat\mu^{*(wc)}(X_i)$ is obtained by weighted least-squares regression of the observed times on the original predictions. The sample generalized $R^2$ is $R_G^2=(R^2,L^2)$, with pseudo-$R^2$ summary $R_P^2=R^2L^2$.}

\subsubsection[Time-restricted generalized R2 before a
specified time horizon]
{{Time-restricted generalized $R^2$ before a
specified time horizon}}
\label{seq: pseudo R2 horizon}

{When follow-up is limited or censoring is
substantial, evaluating prediction accuracy over
the entire time domain may be unstable, especially
near the tail of the event-time distribution.
Zhuang et al. \cite{zhuang2025time} extended the
generalized $R^2$ framework to a prespecified time
horizon $\tau$ by defining the restricted event time}
\begin{equation}
T^{(\tau)}=\min(T,\tau).
\end{equation}

{The corresponding model prediction is the
restricted mean survival time
$\mu^{*(\tau)}(X)=E^*\{T^{(\tau)}\mid X\}$.
Applying the Li--Wang framework to $T^{(\tau)}$
and its model prediction gives the time-restricted
generalized $R^2$,
$\rho_G^2([0,\tau))=
(\rho^2([0,\tau)),\lambda^2([0,\tau)))$,
and its scalar pseudo-$R^2$ summary}
\begin{equation}
\rho_P^2([0,\tau))
=
\rho^2([0,\tau))\lambda^2([0,\tau)).
\end{equation}

{For right-censored data, the sample generalized
$R^2$ is
$R_G^2([0,\tau))=
(R^2([0,\tau)),L^2([0,\tau)))$,
where}
\begin{equation}
\begin{aligned}
R^2([0,\tau))
&=
\frac{
\sum_{i=1}^n \omega_i^{(\tau)}
\{\widehat\mu_{wc}^{*(\tau)}(X_i)
-\overline T_\omega^{(\tau)}\}^2
}{
\sum_{i=1}^n \omega_i^{(\tau)}
\{T_i^{(\tau)}-\overline T_\omega^{(\tau)}\}^2
},\\[6pt]
L^2([0,\tau))
&=
\frac{
\sum_{i=1}^n \omega_i^{(\tau)}
\{T_i^{(\tau)}
-\widehat\mu_{wc}^{*(\tau)}(X_i)\}^2
}{
\sum_{i=1}^n \omega_i^{(\tau)}
\{T_i^{(\tau)}
-\widehat\mu^{*(\tau)}(X_i)\}^2
}.
\end{aligned}
\end{equation}

{Here
$\overline T_\omega^{(\tau)}
=\sum_{i=1}^n \omega_i^{(\tau)}T_i^{(\tau)}$,
and $\widehat\mu_{wc}^{*(\tau)}(X_i)$ is the
linearly calibrated prediction obtained by
weighted least-squares regression of the
restricted event times on their model-based
predictions. The normalized IPCW weights are constructed
from the restricted observed data
$\widetilde Y_i=\min(Y_i,\tau)$ and
$\widetilde\delta_i=\delta_i I(Y_i\le\tau)+I(Y_i>\tau)$,
with $\omega_i^{(\tau)}=\{\widetilde\delta_i/\widehat G_\tau(\widetilde Y_i-)\}/\sum_j\{\widetilde\delta_j/\widehat G_\tau(\widetilde Y_j-)\}$,
where $\widehat G_\tau$ is the Kaplan--Meier estimator
of the censoring survival function based on
$(\widetilde Y_i,1-\widetilde\delta_i)$. The sample pseudo-$R^2$
is $R_P^2([0,\tau))
=R^2([0,\tau))L^2([0,\tau))$.}

{This formulation assesses prediction accuracy
for restricted event times rather than event
times over the entire time domain. Detailed
theoretical properties are provided by
Zhuang et al. \cite{zhuang2025time}.}

\subsubsection[Time-restricted generalized R2
at a specific time point]
{{Time-restricted generalized $R^2$
at a specific time point}}

{When the prediction objective concerns
event occurrence by a specified time $\tau$,
define the binary outcome}
\begin{equation}
\xi^{(\tau)}=I(T\leq\tau).
\end{equation}

{Its model-based prediction is the event
probability $F^*(\tau\mid X)$. Applying the
Li--Wang framework to this binary outcome
and its predicted probability gives the
fixed-time generalized $R^2$,
$\rho_G^2(\tau)
=(\rho^2(\tau),\lambda^2(\tau))$,
and its scalar pseudo-$R^2$ summary}
\begin{equation}
\rho_P^2(\tau)
=
\rho^2(\tau)\lambda^2(\tau).
\end{equation}

{For right-censored data, the corresponding
sample generalized $R^2$ is
$R_G^2(\tau)=(R^2(\tau),L^2(\tau))$,
where}
\begin{equation}
\begin{aligned}
R^2(\tau)
&=
\frac{
\sum_{i=1}^n \omega_i^{(\tau)}
\{\widehat p_{wc,i}(\tau)
-\overline\xi_\omega^{(\tau)}\}^2
}{
\sum_{i=1}^n \omega_i^{(\tau)}
\{\xi_i^{(\tau)}
-\overline\xi_\omega^{(\tau)}\}^2
},\\[6pt]
L^2(\tau)
&=
\frac{
\sum_{i=1}^n \omega_i^{(\tau)}
\{\xi_i^{(\tau)}
-\widehat p_{wc,i}(\tau)\}^2
}{
\sum_{i=1}^n \omega_i^{(\tau)}
\{\xi_i^{(\tau)}
-\widehat F^*(\tau\mid X_i)\}^2
}.
\end{aligned}
\end{equation}

{Here
$\overline\xi_\omega^{(\tau)}
=\sum_{i=1}^n \omega_i^{(\tau)}\xi_i^{(\tau)}$,
and $\widehat p_{wc,i}(\tau)$ denotes the
linearly calibrated prediction obtained
by weighted least-squares regression of
the binary event indicators on the
predicted event probabilities
$\widehat F^*(\tau\mid X_i)$.
The IPCW weights $\omega_i^{(\tau)}$ are defined
in Section~\ref{seq: pseudo R2 horizon}. The sample pseudo-$R^2$
is $R_P^2(\tau)=R^2(\tau)L^2(\tau)$.}

{Unlike the interval-restricted version,
which evaluates predictions of restricted
event times, this formulation evaluates
the accuracy of predicted event probabilities
at a specified time point. Further estimation
details and theoretical results are provided
by Zhuang et al. \cite{zhuang2025time}.}

\medskip
\noindent\textbf{Practical Considerations and Limitations.}
{The generalized $R^2$ framework provides two
complementary measures of predictive performance:
one quantifying explained variation and the other
assessing calibration indirectly through linear
recalibration. Their product, the pseudo-$R^2$,
provides a composite measure of overall prediction
accuracy, analogous to the Brier score. Unlike the
Brier score, however, the pseudo-$R^2$ is scale-free,
facilitating comparisons across different outcomes
and prediction horizons. Moreover, reporting the
two components alongside the pseudo-$R^2$ helps
distinguish limited explained variation from a
need for linear recalibration. The choice among
entire-domain, interval-restricted, and fixed-time
versions should reflect the prediction objective
and available follow-up. Under heavy censoring,
entire-domain estimates can be unstable, whereas
a suitable restricted horizon can improve
finite-sample performance, as illustrated in
Section~\ref{sec: sim}.}

\subsection{Simulation Studies}
\label{sec: sim}

{We conduct three simulation studies under standard
right-censored survival settings to illustrate the
behavior of selected prediction performance measures
implemented in \pkg{PAmeasures}. The first examines
how these measures respond to changes in covariate
effects and event-time variability at the population
level. The second illustrates how different measures
distinguish between prediction models with varying
degrees of misspecification. The third investigates
the effects of censoring, sample size, and evaluation
horizon on estimation accuracy and variability.
Together, these simulations highlight the
complementary properties and practical limitations
of the measures.}

\subsubsection{Data Generation}

{We generate event times from a Cox proportional
hazards model with a Weibull baseline hazard.
Specifically, the event time for individual $i$
is generated as}
\[
T_i =
H_0^{-1}\left[
-\log(U_i)\exp(-\boldsymbol{\beta}^{\top}
\boldsymbol{X}_i)
\right],
\]
{where $U_i\sim\mathrm{Uniform}(0,1)$,
$\boldsymbol{X}_i\sim\mathcal{N}(0,I_2)$ is a
bivariate covariate vector, and
$H_0(t)=(0.5t)^v$ is the Weibull baseline
cumulative hazard function, with inverse
$H_0^{-1}(u)=2u^{1/v}$. The regression
coefficients $\boldsymbol{\beta}$ control
the covariate effects, while $v$ determines
the shape of the event-time distribution.}

{To introduce right censoring, we generate
censoring times from a log-normal distribution,
$\log C_i\sim\mathcal{N}(\mu,\sigma^2)$, where
$\sigma$ is the standard deviation of the
generated log-event times. For a target censoring
rate $\pi_c$, the location parameter $\mu$ is
determined by solving}
\[
\frac{1}{n}\sum_{i=1}^n
\Phi\left(
\frac{\log T_i-\mu}{\sigma}
\right)
=\pi_c,
\]
{where $\Phi$ denotes the standard normal
cumulative distribution function. Given $\mu$,
censoring times are generated as
$C_i=\exp(\mu+r_i)$, with
$r_i\sim\mathcal{N}(0,\sigma^2)$ independently
of the event times. This procedure targets
the specified expected censoring proportion,
although the realized proportion may vary
across simulated datasets. The observed
 time and event indicator are
$Y_i=\min(T_i,C_i)$ and
$\delta_i=I(T_i\leq C_i)$, respectively.
For $\pi_c=0$, no censoring is applied.}

\subsubsection{{Simulation 1: Population-Level Behavior
of Prediction Performance Measures}}

{This simulation examines how selected prediction
performance measures respond to changes in covariate
effects and event-time variability when the predictive
model is correctly specified. Under correct model
specification, $\lambda^2=1$ and
$\rho_P^2=\rho^2=\rho_{NP}^2$, where $\rho_{NP}^2$
is the nonparametric coefficient of determination,
representing the proportion of event-time variation
explained by the true conditional mean. Thus,
pseudo-$R^2$ provides a benchmark for assessing
prediction accuracy in this setting. In each scenario,
we fit a Cox model to a large uncensored training
dataset of size $n=10,000$ and evaluate its predictive
performance on 100 independent uncensored test datasets,
each of size $n=3000$. The measures include pseudo-$R^2$,
the C-index, Brier score, time-dependent AUC\icirev{, and ICI}.
The evaluation time for the Brier score, time-dependent
AUC, and ICI is the median event time in each test dataset.
Because the test data are uncensored and the C-index
is evaluated over the entire time domain, Harrell's
and Uno's C-indices coincide; hence, only one
C-index is reported.}

{We consider the following parameter settings:}
\begin{itemize}
\item $1/v \in \{0.5,1,1.5,2\}$;
\item $\boldsymbol{\beta} \in
\left\{
(0.5,-0.5)^\top,\,
(0.7,-0.7)^\top,\,
(1,-1)^\top,\,
(1.5,-1.5)^\top
\right\}$.
\end{itemize}

{The regression coefficients $\boldsymbol{\beta}$
determine the covariate effects, while the Weibull
shape parameter $v$ influences the variability of
event times. We vary one parameter at a time,
holding the other at its default value:
$\boldsymbol{\beta}=(1,-1)^\top$ and $v=1$.
In the scenarios considered, increasing $1/v$
corresponds to greater event-time variability.}

\begin{figure}
    \centering
    \includegraphics[width=1\linewidth]{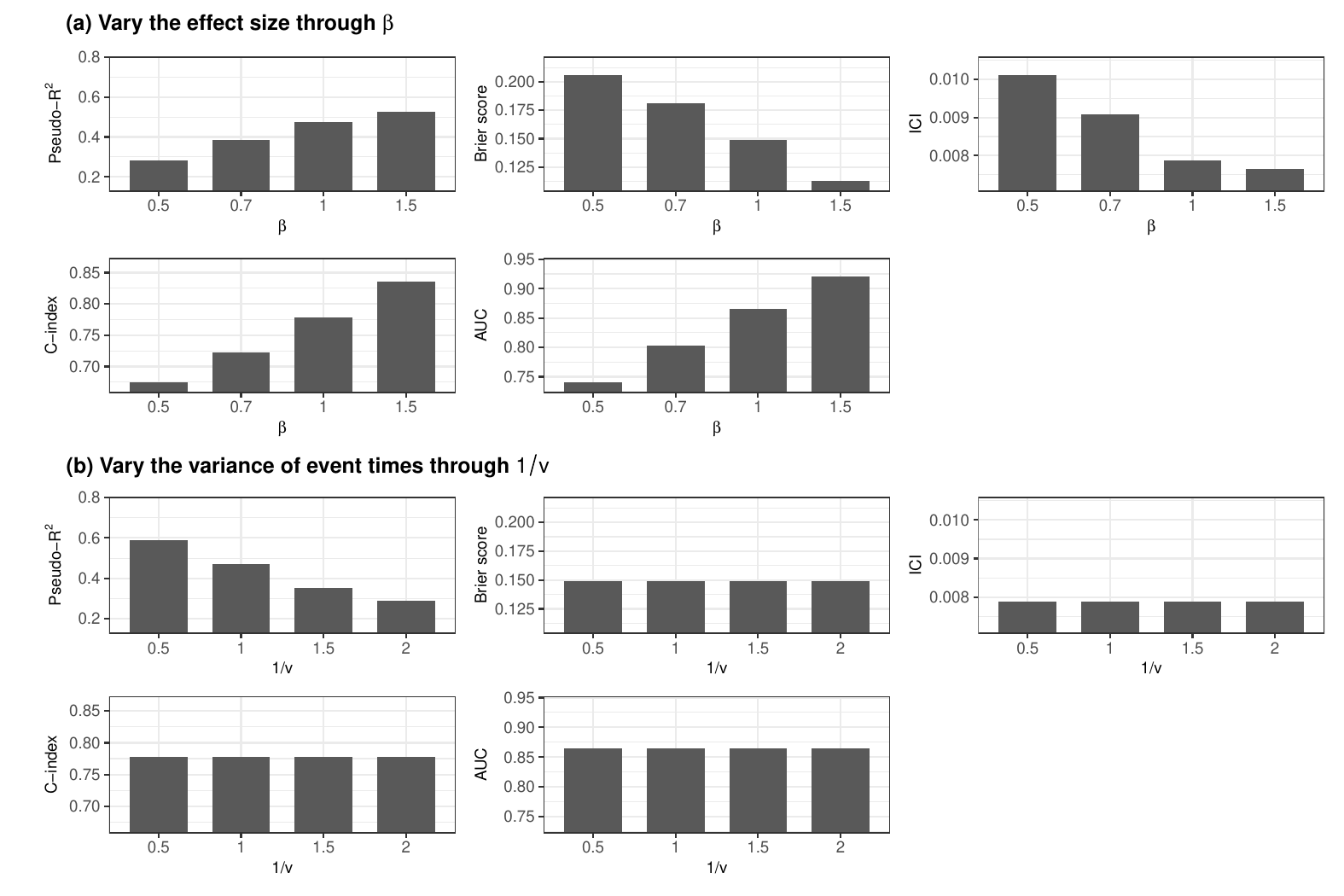}
    \caption{{Simulation~1: metric averages from 100 uncensored test replications under the Cox data-generating model. The displayed comparisons concern $\rho_P^2$, Brier score, C-index, AUC\icirev{, and ICI}. The upper group of panels varies the covariate effect vector $\boldsymbol{\beta}$ with $v=1$. The lower group varies $1/v$, with larger values corresponding to greater event-time variability, while fixing $\boldsymbol{\beta}=(1,-1)^\top$.}}
    \label{fig:4}
\end{figure}

{Figure~\ref{fig:4} summarizes the population-level
simulation results. Figure~1(a) shows that as the
magnitude of the regression coefficients
$\boldsymbol{\beta}$ increases, pseudo-$R^2$,
the C-index, and time-dependent AUC increase,
while the Brier score decreases. These results
indicate improved prediction performance with
stronger covariate effects, as consistently
reflected by all measures.}

{Figure~1(b) shows that as $1/v$ increases,
event times become more variable, and prediction
accuracy decreases, as reflected by the substantial
decline in pseudo-$R^2$. In contrast, the C-index
and time-dependent AUC remain essentially unchanged,
indicating that the discriminatory ability of the
model is largely unaffected. The Brier score also
remains relatively stable, failing to capture the
reduction in prediction accuracy reflected by
pseudo-$R^2$. This may be partly because the
Brier score evaluates prediction error on the
probability scale at a specified time horizon,
rather than measuring the proportion of event-time
variation explained by the model.
\icirev{ICI remains low across the correctly specified
scenarios and is essentially unchanged as $1/v$ varies.}}

\subsubsection{{Simulation 2: Comparison of Prediction Models}}

{This simulation illustrates how different prediction
performance measures distinguish models with varying
types and degrees of misspecification. We consider two
settings: a linear data-generating mechanism and a
nonlinear mechanism involving interaction and quadratic
effects. In both settings, prediction models are fitted
using a large training dataset, and their predictive
performance is evaluated on independent test datasets.}

\medskip
\noindent\textit{(a) Linear setting.}

\begin{figure}
    \centering
    \includegraphics[width=1\linewidth]{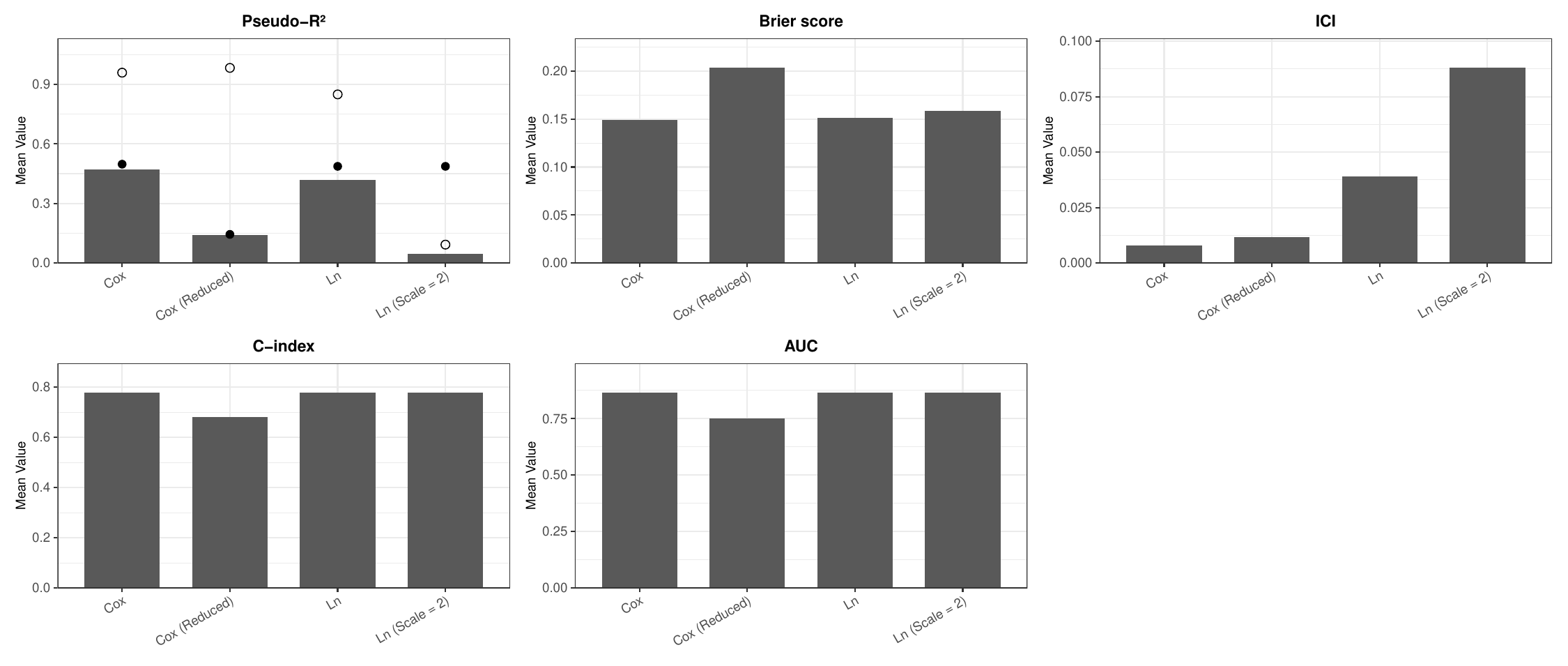}
    \caption{{Simulation 2(a): Comparison of prediction
performance measures across four models under a
linear Cox data-generating mechanism. The models
include a full Cox model, a reduced Cox model
containing only $X_2$, a log-normal accelerated
failure time (AFT) model, and a log-normal AFT
model with the error scale fixed at 2.
Event times are generated with
$\boldsymbol{\beta}=(1,-1)^\top$ and $v=1$.
Results are averaged over 100 independent
uncensored test datasets of size $n=3000$,
using models fitted to an independent training
dataset of size $n=10,000$. In the pseudo-$R^2$ panel,
bars show pseudo-$R^2$, filled circles show $R^2$
($\rho^2$), and open circles show $L^2$ ($\lambda^2$).}}
\label{fig:5}
\end{figure}

{As in Simulation 1, event times are generated from
a Cox model with two covariates, using
$\boldsymbol{\beta}=(1,-1)^\top$ and $v=1$.
We consider four prediction models: a full Cox model
including both covariates, a reduced Cox model
including only $X_2$, a log-normal accelerated
failure time (AFT) model, and a log-normal AFT
model with a fixed error scale parameter.
The AFT models assume}
\[
\log T
=
\mu+\boldsymbol{\gamma}^{\top}\boldsymbol{X}
+\sigma W,
\]
{where $\mu$ is the intercept,
$\boldsymbol{\gamma}$ is the regression coefficient
vector, $\sigma$ is the scale parameter, and
$W\sim N(0,1)$. One AFT model estimates $\sigma$
from the data, whereas the other fixes $\sigma=2$
to introduce additional model misspecification.
All models are fitted using a large uncensored
training dataset of size $n=10,000$. Their
predictive performance is evaluated on 100
independent uncensored test datasets, each of
size $n=3000$. The Brier score, time-dependent AUC,
and ICI are evaluated at the median event time in the
training dataset, fixed across models and replications.
The results are summarized in Figure~\ref{fig:5}.}

{All measures indicate that the full Cox model
outperforms the reduced Cox model, as expected
under the data-generating mechanism. However,
the C-index and time-dependent AUC yield nearly
identical values for the full Cox model and
the two AFT models, reflecting their similar
risk rankings. In contrast, pseudo-$R^2$
distinguishes these models in terms of overall
prediction accuracy. Examining the generalized
$R^2$ components provides further insight:
the two AFT models have nearly identical
explained-variation components $\rho^2$,
whereas fixing the error scale at 2 substantially
reduces the calibration-related component
$\lambda^2$. Thus, the lower pseudo-$R^2$
of the fixed-scale AFT model reflects greater
potential improvement in prediction accuracy
through linear recalibration. \icirev{The AFT models
have higher ICI than the full Cox model, particularly
when the error scale is fixed at 2.} These results
illustrate how models with similar discrimination
can differ in overall prediction accuracy.}

\medskip
\noindent\textit{(b) Nonlinear setting.}

{To examine model misspecification arising
from nonlinear covariate effects, we generate
event times from a Cox model with interaction
and quadratic terms:}
\[
h(t\mid X_1,X_2)
=
h_0(t)\exp\{
\beta_1X_1+\beta_2X_2+
\beta_{12}X_1X_2+\beta_{11}X_1^2
\},
\]
{where
$\boldsymbol{\beta}=(1,-1,-0.5,0.5)^\top$,
$\boldsymbol{X}_i\sim N(0,I_2)$,
and the Weibull shape parameter is $v=3$.
We compare three prediction models: a Cox
proportional hazards model, a log-normal AFT
model, and a random survival forest (RF).
All three models use only $X_1$ and $X_2$
as predictors, without explicitly including
the interaction or quadratic terms. Unlike
the Cox and AFT models with linear predictors,
RF can capture nonlinear and interaction
effects through its flexible tree structure.
All models are fitted to a training dataset of size
$n=10,000$ and evaluated on 100 independent uncensored
test datasets, each of size $n=3000$. The evaluation
time is the median event time in the training dataset,
as in the linear setting.}

\begin{figure}
    \centering
    \includegraphics[width=0.8\linewidth]{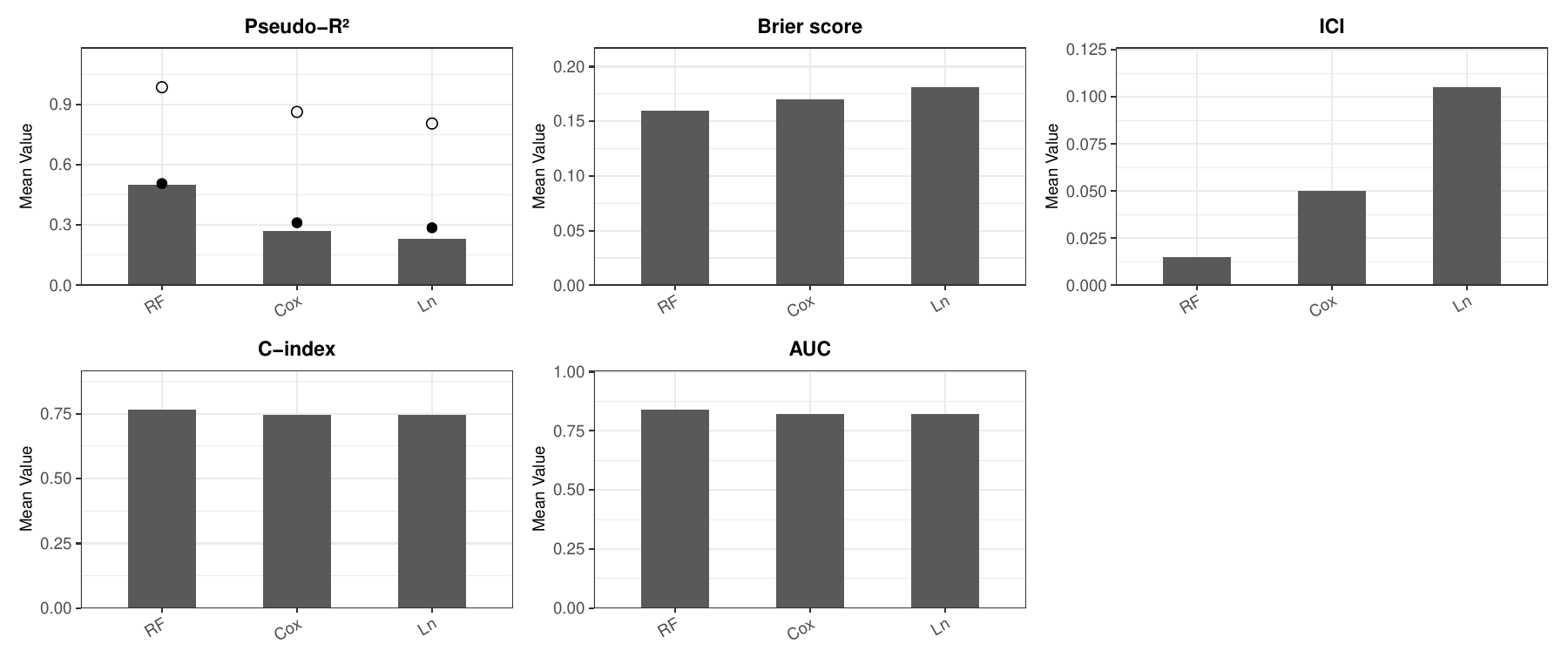}
    \caption{{Simulation 2(b): Comparison of prediction
performance measures across three models under a
nonlinear Cox data-generating mechanism with
interaction and quadratic covariate effects.
The models include a Cox proportional hazards
model, a log-normal accelerated failure time
(AFT) model, and a random survival forest (RF),
all using only the two original covariates as
predictors. Event times are generated with
$\boldsymbol{\beta}=(1,-1,-0.5,0.5)^\top$
and $v=3$. Results are averaged over 100
independent uncensored test datasets of
size $n=3000$. In the pseudo-$R^2$ panel,
bars show pseudo-$R^2$, filled circles show $R^2$
($\rho^2$), and open circles show $L^2$ ($\lambda^2$).}}
\label{fig:5.2}
\end{figure}

{Figure~\ref{fig:5.2} shows that RF achieves
better prediction performance than the Cox
and AFT models across the measures considered.
The generalized $R^2$ components provide
additional information: RF has a higher
explained-variation component $\rho^2$
and a calibration-related component
$\lambda^2$ closer to 1, indicating both
greater explained variation and less
potential improvement through linear
recalibration. These findings illustrate
how complementary performance measures
can characterize the predictive advantages
of a model that better captures nonlinear
covariate effects.}

\subsubsection{{Simulation 3: Effects of Censoring,
Sample Size, and Evaluation Horizon}}

{This simulation examines how censoring, sample
size, and evaluation horizon affect the estimation
accuracy and variability of selected prediction
performance measures. We consider censoring rates
$\pi_c\in\{0,0.3,0.7\}$, sample sizes
$n\in\{300,3000\}$, and evaluation horizons
$\tau$ corresponding to the 90th and 50th
percentiles of the event-time distribution,
determined from an uncensored reference dataset
of 10,000 subjects. Predictions are obtained
from the Cox model fitted to the large uncensored
training dataset ($n=10,000$) in Simulation~1.
For each scenario, we generate 100 independent
test datasets and evaluate the selected measures.
The remaining parameters are fixed at
$\boldsymbol{\beta}=(1,-1)^\top$ and $v=1$.
For each test dataset, estimation error is
defined as the difference between the sample
estimate and its corresponding Monte Carlo
reference value, obtained by averaging the
measure over 100 uncensored test datasets
of size $n=3000$ at the same evaluation horizon.}

\begin{figure}
    \centering
    \includegraphics[width=1\linewidth]{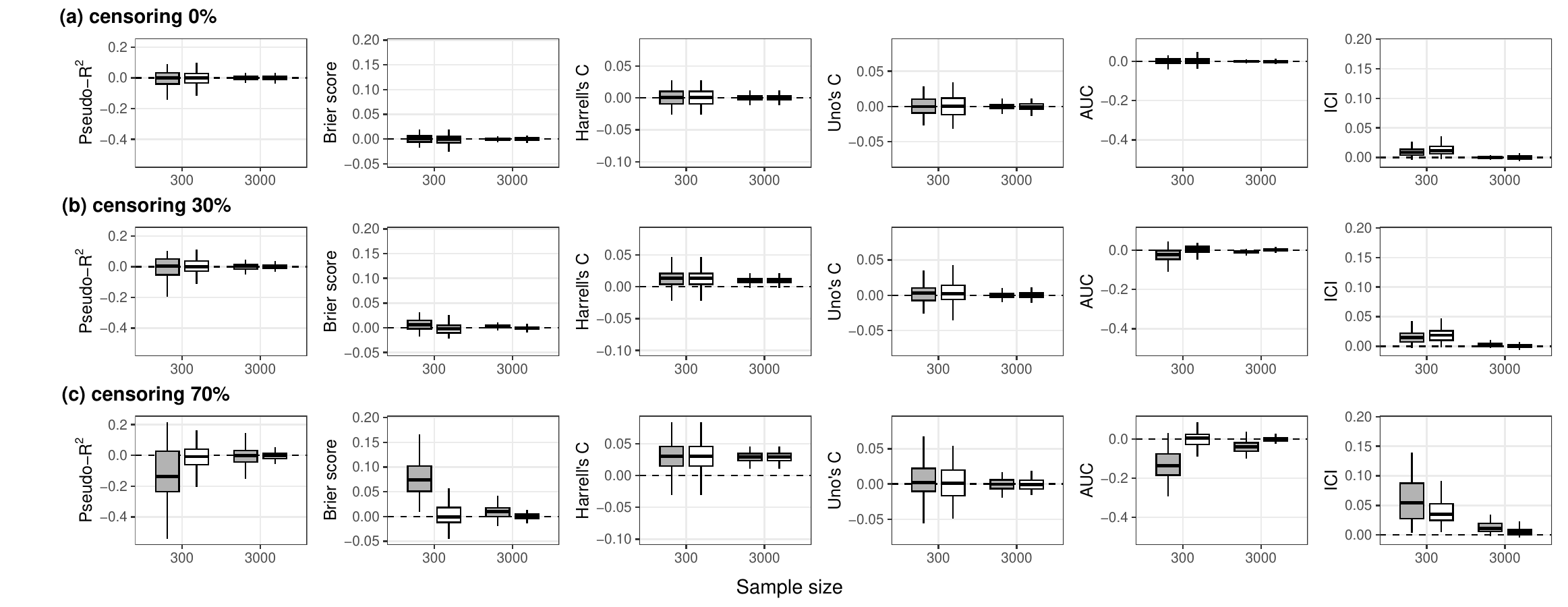}
    \caption{{Simulation 3: Effects of censoring,
sample size, and evaluation horizon on estimation
errors for pseudo-$R^2$, Brier score, Harrell's
C-index, Uno's C-index, time-dependent AUC\icirev{, and ICI}.
Each simulation scenario is repeated 100 times.
Estimation error is defined relative to the
corresponding Monte Carlo reference value.
Rows correspond to censoring rates of 0\%,
30\%, and 70\%, and the horizontal axes
indicate sample size. Gray and white boxes
represent evaluation horizons at the 90th
and 50th percentiles of the event-time
distribution, respectively. Event times
are generated from a Cox model with
$\boldsymbol{\beta}=(1,-1)^\top$ and $v=1$.}}
\label{fig:6}
\end{figure}

{Figure~\ref{fig:6} presents boxplots of
the estimation errors across the simulation
scenarios. Overall, estimation errors tend
to become less variable as sample size
increases, whereas heavier censoring generally
increases their variability and may introduce
systematic deviations from the reference values.
Under heavy censoring, several measures
exhibit substantial estimation errors when
the evaluation horizon is set at the 90th
percentile of the event-time distribution.
Restricting the horizon to the 50th percentile
generally reduces estimation variability and
systematic error, although it also changes
the prediction target. Uno's C-index remains
relatively stable at the longer horizon,
while its variability increases slightly
at the shorter horizon when $n=3000$,
possibly because fewer event pairs contribute
to the estimation. Harrell's C-index remains
unchanged across the two horizons because
its estimator does not incorporate a time
restriction. \icirev{ICI estimates at $n=300$ were
higher than the Monte Carlo reference values even
without censoring. This upward shift reflects
finite-sample variability in the estimated
calibration curve, as taking absolute differences
prevents random deviations from predicted risks
from cancelling out.} These findings illustrate
the importance of considering censoring,
sample size, and available follow-up when
selecting an evaluation horizon for prediction
performance assessment.}

\section{Performance Metrics for Complex Survival Settings}\label{sec:metrics_cr_complex}

The performance metrics introduced in the previous section were developed for right-censored survival data, where each subject experiences a single, identical event type. In practice, however, survival studies often involve more complex event structures or sampling designs, such as competing risks, case-cohort, or nested case-control studies, which require modified definitions of prediction accuracy. This section extends the previously discussed metrics to these complex settings and summarizes methods that have been developed to accommodate such scenarios.

\subsection{Extensions to Competing Risks}
This subsection summarizes performance metrics tailored to competing risks settings, discussing their definitions, estimands, and key considerations.

\subsubsection{C-index}

Wolbers et al. \cite{wolbers2014concordance} extended the C-index to competing risks settings, where the event of interest may be precluded by alternative failure types. This extension generalizes Uno's C-index by incorporating competing risk models, such as the Fine–Gray model, to evaluate discrimination for the event of interest while accounting for competing events.

At the population level, the truncated C-index for the event of interest (e.g., cause 1) at time $t$ is defined as
\[
C_1(t) = 
\frac{
E_{X_i,X_j}\!\left[ Q^{ij}(t)\int_0^t (1 - F_1(s \mid X_j))\, dF_1(s \mid X_i) \right]
}{
E_{X_i,X_j}\!\left[\int_0^t (1 - F_1(s \mid X_j))\, dF_1(s \mid X_i)\right]},
\]
where $Q^{ij}(t) = I \{M(t, X_i) > M(t, X_j)\}$ indicates a concordant pair, and $F_1(t \mid X)$ is the cause-specific cumulative incidence function (CIF). {Here, $M(t,X)$ is a model-derived risk score, with larger values indicating higher risk.}

In the presence of right censoring, let \(D_i \in \{1,2,\ldots\}\) denote the event type, and define 
\(\Delta_i = \delta_i D_i\), where \(\delta_i = I(T_i \le C_i)\) is the censoring indicator. 
Then an IPCW estimator is used:
\[
\widehat{C}_1(t) =
\frac{
\sum_{i=1}^n \sum_{j=1}^n 
\left( \tilde{A}_{ij} \widehat{W}_{ij,1}^{-1} + \tilde{B}_{ij} \widehat{W}_{ij,2}^{-1} \right)
Q^{ij}(t)\, \tilde{N}_i^1(t)
}{
\sum_{i=1}^n \sum_{j=1}^n 
\left( \tilde{A}_{ij} \widehat{W}_{ij,1}^{-1} + \tilde{B}_{ij} \widehat{W}_{ij,2}^{-1} \right)
\tilde{N}_i^1(t)},
\]
where
\[
\tilde{N}_i^1(t) = I\{Y_i \le t,\, \Delta_i = 1\}, \quad
\tilde{A}_{ij} = I\{Y_i < Y_j\}, \quad
\tilde{B}_{ij} = I\{Y_i \ge Y_j,\, \Delta_j = 2\},
\]
and the IPCW weights are
\[
\widehat{W}_{ij,1} = \widehat{G}(Y_i{-} \mid X_i)\, \widehat{G}(Y_i \mid X_j), \qquad
\widehat{W}_{ij,2} = \widehat{G}(Y_i{-} \mid X_i)\, \widehat{G}(Y_j{-} \mid X_j),
\]
where $\widehat{G}(t \mid X)$ is the estimated censoring {survival} function, typically from a Cox model or the KM estimator.
{The minus sign denotes a left limit. The C-index implementation used below employs a marginal KM estimate of censoring survival.}

This estimator targets the cause-specific concordance probability for the event of interest. 
Values of $C_1(t)$ close to 1 indicate excellent discriminative ability, whereas values near 0.5 imply that the model performs no better than random ranking.

\subsubsection{Time-dependent AUC}
Wu and Li \cite{wu2018quantifying} {developed nonparametric estimators of time-dependent ROC curves and AUC for evaluating discrimination in competing risks data}. This method extends classical time-dependent AUC estimation by {assigning censored observations an estimated conditional probability} of experiencing the event of interest by time~$\tau$.

At the population level, the time-dependent AUC is defined as
\[
\mathrm{AUC}(\tau)=P (\eta_i>\eta_j \,|\, T_i\le\tau,D_i=k,\, \{T_j>\tau\}\cup\{T_j\le\tau,D_j\ne k\}),
\]
where cases are individuals who experience the event of interest (type~$k$) {by} time~$\tau$, and controls {include both individuals with a competing event by $\tau$ and those remaining event-free beyond $\tau$}. 

{Taking type 1 as the event of interest, the censoring adjustment uses each subject's estimated probability of having that event by time~$\tau$:}
\begin{align}
    \widehat W_{1i}
= 
\left\{I(\Delta_i=0)\frac{\widehat F_1(\tau\mid \eta_i)-\widehat F_1(Y_i\mid \eta_i)}{\widehat S(Y_i\mid \eta_i)}
+ I(\Delta_i=1)\right\}I(Y_i\le\tau),\label{eq:cr_weighting_auc}
\end{align}
where $\widehat F_1(t \mid \eta)$ and $\widehat S(t \mid \eta)$ {estimate the type-1 CIF and event-free survival probability through kernel smoothing over risk scores}.

Using these weights, the empirical AUC estimator is
\[
\widehat{\mathrm{AUC}}_A(\tau)
= 
\frac{\sum_i\sum_j \widehat W_{1i}\!\left(1-\widehat W_{1j}\right)I(\eta_i>\eta_j)}
{\sum_i\sum_j \widehat W_{1i}\!\left(1-\widehat W_{1j}\right)}.
\]

Values of $\mathrm{AUC}(\tau)$ close to~1 indicate strong discriminative ability for the event of interest, whereas values near 0.5 imply performance no better than random {ordering}.

\subsubsection{{Integrated Calibration Index}}\label{sec:ici_cr}

{For competing risks, ICI evaluates calibration of the predicted CIF for the event of interest \cite{austin2022competing}. Let $p_{1i}(t)=\widehat F_1(t\mid X_i)$ and $c_{1t}(p)=P\{T\le t,D=1\mid p_{1i}(t)=p\}$. The sample estimator is}
{
\[
\widehat{\mathrm{ICI}}_1(t)=\frac{1}{n}\sum_{i=1}^n
\left|p_{1i}(t)-\widehat c_{1t}\{p_{1i}(t)\}\right|.
\]
}
{We estimate $\widehat c_{1t}$ using nearest-neighbor smoothing of the predicted CIF \cite{stute1984asymptotic}, applying the Aalen--Johansen estimator within each neighborhood \cite{aalen1978empirical}. This estimates the observed cumulative incidence while accounting for competing events and right censoring. ICI lies in $[0,1]$, with smaller values indicating better calibration of the predicted CIF at time $t$.}

\subsubsection{Brier score}

Wu and Li \cite{wu2018quantifying} {also considered the Brier score for predictions of the target-event CIF at time~$\tau$}.

At the population level, the prediction error for event type~{1} at time~$\tau$ is defined as
\[
BS_{cr}(\tau) = E\!\left[ \left\{ I(T \le \tau, {D = 1}) - U_{CIF} \right\}^2 \right],
\]
where $U_{CIF}$ denotes the predicted CIF for the event of interest. 

Under right censoring, the prediction error is estimated {using the conditional case probabilities defined above}:
\[
\widehat{BS}_{cr}(\tau) 
= 
\frac{1}{n} \sum_{i=1}^{n}
\left[
\widehat{W}_{1i}(1 - U_{CIF,i})^2 
+ 
\left(1 - \widehat{W}_{1i}\right) {U_{CIF,i}^2}
\right],
\]
where $\widehat{W}_{1i}$ denotes the same subject-specific {case probability} as in the time-dependent AUC estimator (Equation~\eqref{eq:cr_weighting_auc}).

Values of {$\widehat{BS}_{cr}(\tau)$} close to 0 indicate {low probability prediction error} for the event of interest, whereas higher values reflect poorer predictive accuracy.

\subsubsection[Time-restricted generalized R2]{{Time-restricted generalized $R^2$ and its pseudo-$R^2$ summary}}
Zhuang et al. \cite{zhuang2025time} proposed a time-restricted {generalized $R^2$ framework} to evaluate the predictive accuracy of a model’s CIF under right-censored competing risks, either before a specified time horizon or at a specific time point. This method {extends} the Li–Wang {generalized $R^2$ framework}, addressing the challenge that CIFs are {generally} not proper distribution functions over the entire time domain.

\paragraph{{Time-restricted generalized $R^2$ before a specified time horizon}}\label{sec: cr R2}

At the population level, let $(T, D)$ denote the event time and event type, with $\tau$ representing a prespecified time point. We define the restricted working event time as
\[
T^{(1,\tau)} = 
\begin{cases}
T, & \text{if } T \le \tau,\, D = 1,\\
\tau, & \text{if } T > \tau \text{ or } (T \le \tau,\, D \ne 1).
\end{cases}
\]
Let $F_1^*(t \mid X)$ denote the model-predicted CIF for the event of interest (e.g., event type~1).
Then $F^{(1,\tau)}(t) = P(T^{(1,\tau)} \le t)$ and its predictive version $F^{(1,\tau)*}(t\mid X)$ are proper {distribution functions supported on $[0,\tau]$, with the remaining probability mass assigned to $\tau$}.
{In equation~\eqref{eq:liwang_components}, replace $T$ by $T^{(1,\tau)}$ and $\mu^*(X)$ by the mean under the predictive distribution $F^{(1,\tau)*}(\cdot\mid X)$. The corrected prediction $\mu^{*(c)}(X)$ is obtained by the same least-squares linear correction, now using the restricted working event time as the outcome. This defines the generalized $R^2$, $\rho_{G,1}^2([0,\tau))=(\rho_1^2([0,\tau)),\lambda_1^2([0,\tau)))$, with pseudo-$R^2$ summary $\rho_{P,1}^2([0,\tau))=\rho_1^2([0,\tau))\lambda_1^2([0,\tau))$.}

{The sample measures use the component estimators in Section~\ref{sec: Li R2 original} with the restricted working outcome and IPCW weights below. Here $Y_i=\min(T_i,C_i)$, $\Delta_i=0$ denotes censoring, and $\Delta_i>0$ denotes an observed event of any cause:}
{
\[
q_i=\frac{I(\Delta_i>0)}{\widehat G(Y_i-\mid X_i)},
\qquad w_i=\frac{q_i}{\sum_j q_j}.
\]
}
{The censoring survival function $\widehat G$ is estimated from the original follow-up times and censoring indicators, and weights are evaluated at the original event times. Restricting the working outcome does not by itself limit the censoring support required for weighting to $[0,\tau]$; further methodological details are given by Zhuang et al. \cite{zhuang2025time}.}

\paragraph{{Time-restricted generalized $R^2$ at a specific time point}}

At the population level, define a working binary event indicator at time $\tau$ as
\[
\xi^{(1,\tau)}=I(T\le\tau,\,D=1).
\]
{In equation~\eqref{eq:liwang_components}, replace $T$ by $\xi^{(1,\tau)}$ and $\mu^*(X)$ by $F_1^*(\tau\mid X)$. The corrected prediction $\mu^{*(c)}(X)$ is obtained by the same least-squares linear correction, now using the binary event indicator as the outcome. This defines the generalized $R^2$, $\rho_{G,1}^2(\tau)$, and its pseudo-$R^2$ summary, $\rho_{P,1}^2(\tau)$. IPCW yields the corresponding sample versions, $R_{G,1}^2(\tau)$ and $R_{P,1}^2(\tau)$. This version evaluates event probabilities at $\tau$, whereas the interval version evaluates restricted event-time predictions.}
{The point-version implementation uses the same IPCW weights and the inclusive endpoint convention $I(Y_i\le\tau,\Delta_i=1)$, consistent with the population definition and the target-event CIF.}

\subsection{Extensions to Complex Sampling Designs}
In large epidemiologic or cohort studies, collecting covariate information on all participants may be costly or impractical. Sampling-based designs, such as case-cohort and nested case-control studies, offer cost-efficient alternatives by collecting detailed covariate information on selected participants \cite{prentice1986case, langholz1996risk, langholz1994sampling, sharp2014review, ganna2012risk}. In this section, we focus on prediction performance evaluation for right-censored survival data without competing risks under these sampling designs.

The population-level definitions of prediction performance measures remain unchanged under these designs. However, their estimation must account for unequal sampling probabilities to estimate the corresponding full-cohort performance measures. This is accomplished using design-specific sampling weights.

We consider four commonly used designs: (1) unstratified case-cohort, (2) unmatched nested case-control, (3) stratified case-cohort, and (4) matched nested case-control. Below, we briefly describe each design and its associated sampling weights. The weighted estimators of the prediction performance measures are provided in Appendix~\ref{app:weighted_metrics}.

\subsubsection{Unstratified Case-Cohort Design}

In an unstratified case-cohort design, a random subcohort is drawn from the full cohort, and all incident cases outside the subcohort are added. Each case receives weight 1, whereas non-case subjects are weighted by the inverse of the sampling fraction of non-failures:
\[w_k = \frac{o_0}{g_0},\]
where $o_0$ is the number of non-failures in the entire cohort and $g_0$ is the number of non-failures in the sampled subcohort.

\subsubsection{Unmatched Nested Case-Control Design}
In the unmatched nested case-control (NCC) design, for each event time $t_j$, $m$ controls are sampled from all individuals still at risk. {Cases receive weight 1. For sampled non-case subjects, weights} are assigned as the inverse of the probability that subject $k$ is ever selected as a control:
\[
w_k = 
\left[
1 - 
\prod_{t_j \le t_k}
\left(
1 - 
\frac{m}{n(t_j)-1}
\right)
\right]^{-1},
\]
where $n(t_j)$ is the total number at risk at time $t_j$, {$m$ is the number of controls sampled per case}, 
and $t_k$ is the follow-up time to event or censoring for subject~$k$.
{The NCC formulas presented here assume distinct failure times and at least $m$ eligible controls in each relevant risk set.}

\subsubsection{Stratified Case-Cohort Design}
When the cohort is divided into strata (e.g., by sex or age), sampling is performed within each stratum. Cases again have weight~1, while {non-case} subcohort members are weighted by the inverse of the stratum-specific sampling fraction:
\[
w_k = 
\frac{o_{0s}}{g_{0s}},
\]
where $o_{0s}$ and $g_{0s}$ denote the numbers of non-failures in stratum~$s$ in the full cohort and in the subcohort, respectively.

\subsubsection{Matched Nested Case-Control Design}
In matched NCC studies, each case at time $t_j$ is matched to $m$ controls selected from the same stratum $s$ based on matching variables. {Cases receive weight 1. For sampled non-case subjects, weights} are assigned as the inverse of the inclusion probability within the corresponding matching stratum:
\[
w_k =
\left[
1 - 
\prod_{t_j \le t_k}
\left\{
1 - 
\frac{m}{n_s(t_j)-1}
I(U_j = U_k)
\right\}
\right]^{-1},
\]
where $n_s(t_j)$ is the number at risk in stratum~$s$ at time~$t_j$, and $I(U_j = U_k)$ indicates whether individual~$j$ shares the same matching variables as subject~$k$.

{These weights are incorporated into the performance estimators to account for the sampling design when estimating the corresponding full-cohort quantities.}

\section{\pkg{PAmeasures} Package: Implementation and Illustrative Examples}\label{sec:imp and illu}

This section provides an overview of how to compute prediction accuracy metrics using the \pkg{PAmeasures} package across three major survival data settings: (1) right‐censored data, (2) competing risks, and (3) sampling‐based designs such as case-cohort and nested case-control studies. For each setting, we present a step‐by‐step code example illustrating how to compute and interpret the relevant metrics in practice, while outlining the required inputs and outputs at each stage. The goal is to guide users through a complete workflow, from model fitting to metric computation and prediction comparison. In all examples, data are randomly divided into training and test sets with a 2:1 ratio. Models are fitted using the training data, and predictive performance is evaluated on the test data.

\subsection{Overview of the \pkg{PAmeasures} Package}

The \pkg{PAmeasures} package adopts a modular design that separates prediction from evaluation, providing flexibility and consistency across different models and study designs. For each type of survival data, the prediction modules generate model-based risk estimates for commonly used models (e.g., Cox proportional hazards, AFT, Fine–Gray). Users are not restricted to these built-in implementations: if risk estimates are obtained from other models (e.g., deep-learning–based survival models), they can be supplied directly to the evaluation modules. This structure enables a unified workflow regardless of the fitted model or design setting.

\subsection{Right-Censored Example:  Mayo Clinic Primary Biliary Cirrhosis Study (PBC)}

As an illustrative right-censored survival example, we use the Mayo Clinic Primary Biliary Cirrhosis (PBC) dataset. The study, conducted between 1974 and 1984 to evaluate D-penicillamine as a treatment for PBC, includes 312 subjects with a median follow-up of 5.04 years. In this analysis, the outcome of interest is time to death (event rate: 0.40). Following the Mayo Risk Score (MRS) framework \cite{dickson1989prognosis}, we use five covariates: age, serum bilirubin, serum albumin, standardized blood clotting time, and edema status. Serum bilirubin, serum albumin, and clotting time are log-transformed for analysis.

\subsubsection{Fit Survival Models}

To illustrate the workflow of \pkg{PAmeasures}, we first prepare the dataset and then fit three survival models for comparison:
\begin{enumerate}
    \item Cox proportional hazards model including all covariates,
    \item Reduced Cox model including only age and edema, and
    \item Weibull AFT model including all covariates.
\end{enumerate}

\noindent\begin{minipage}{\linewidth}
\begin{lstlisting}[caption={Fitting Cox and Weibull models in the PBC dataset.},label=code_rc_model, basicstyle=\fontsize{8}{10}\selectfont\ttfamily]
## Fit models
m.cox1 <- coxph(Surv(time, status) ~ ., data = train_df, x = TRUE, y = TRUE)
m.cox2 <- coxph(Surv(time, status) ~ ., data = train_df[,c(1:2,3,7)], x = TRUE, y = TRUE)
m.wei1 <- survreg(Surv(time, status) ~ ., data = train_df, dist = "weibull", x = TRUE, y = TRUE)
\end{lstlisting}
\end{minipage}

\subsubsection{Apply Prediction Module}\label{sec: RC example}

For right-censored survival data, \pkg{PAmeasures} provides two functions to generate model-based predicted mean survival time (see Table~\ref{tab: rc pred} for details):

\begin{itemize}
  \item {\code{pa\_predict\_coxph()}}: Computes subject-level predicted mean survival time for a Cox proportional hazards model. It returns predicted mean survival time, observed survival times, and event indicators for subsequent evaluation.
  
  \item {\code{pa\_predict\_survreg()}}: Performs analogous computations for AFT models fitted via \code{survreg}, supporting flexible error distributions such as Weibull and log-normal.
\end{itemize}

In this step, we use the prediction module to generate prediction objects for the three models, which contain, for each subject in the test set, the predicted mean survival time and the corresponding linear predictors. We then combine the three prediction objects into a list for downstream metric evaluation.

\noindent\begin{minipage}{\linewidth}
\begin{lstlisting}[caption={Generate predicted values and combine them for evaluation.},label=code_rc_pred, basicstyle=\fontsize{8}{10}\selectfont\ttfamily]
## Generate predicted survival probabilities
pred1 <- pa_predict_coxph(model = m.cox1, covs = covs, new_data = test_df) 
pred2 <- pa_predict_coxph(model = m.cox2, covs = covs2, new_data = test_df2)
pred3 <- pa_predict_survreg(model = m.wei1, covs = covs, new_data = test_df) 

## Combine predictions for the following metric computation
mods <- list(
  Cox = pred1,
  Cox.Reduce = pred2,
  Weibull.AFT = pred3
)
\end{lstlisting}
\end{minipage}

\subsubsection{Performance Evaluation Module}\label{sec: RC eval}

For performance evaluation, users may supply predictions generated from the built-in functions or externally computed {survival probabilities and expected survival times}. The following two functions compute a comprehensive suite of performance metrics and generate summary visualizations (see Table~\ref{tab:surv-summary} and Table~\ref{tab:summary-pred-plot}):

\begin{itemize}
  \item {\code{pa\_summarize()}}: Computes a comprehensive collection of predictive performance metrics based on the supplied prediction objects. {The measures reviewed here are the Li--Wang generalized $R^2$ components and their pseudo-$R^2$ summary, Harrell's C-index, Uno's C-index, time-dependent AUC, Brier score, and ICI.} {For Harrell's and Uno's C-indices, tied prediction scores receive half credit, following the convention implemented in \pkg{survival} \cite{survival-package}.}
  \item {\code{pa\_plot\_summary()}}: Produces visual comparisons of model performance. The plots display observed survival times with the predicted mean survival curve at different levels of the risk score. The function accepts a list of prediction objects and offers optional arguments, for example, specifying plot titles, adding legends, or inverting the risk score to ensure comparability across modeling frameworks. {These plots provide a descriptive view of prediction patterns and should be interpreted alongside the numerical metrics. Visual agreement alone does not establish calibration, particularly when follow-up is censored.}
\end{itemize}

In the example below, we pass the list of prediction objects to both the summary and plotting functions to generate the evaluation tables and visual comparisons. {For the summary table, we use the default evaluation settings, with time-dependent AUC and Brier score evaluated near the median test-set follow-up.} For visualization, we supply the list of model-specific prediction objects, specify the plot titles and number of columns, and invert the risk score for the AFT model. 

\noindent\begin{minipage}{\linewidth}
\begin{lstlisting}[caption={Generate evaluation summary and visualization.},label=code_rc_eval, basicstyle=\fontsize{8}{10}\selectfont\ttfamily]
pa_summarize(mods,
  metrics = c("r_square", "l_square", "pseudo_r2",
              "harrell_c", "uno_c", "brier_score",
              "td_auc", "ici"))

pa_plot_summary(
  data_list = mods, ncol = 3,
  titles = c("Cox PH", "Cox PH (Reduced)", 
             "Weibull AFT"), 
  invert_linear = c(FALSE, FALSE, TRUE) 
)
\end{lstlisting}
\end{minipage}

\begin{figure}
    \centering
    \includegraphics[width=1\linewidth]{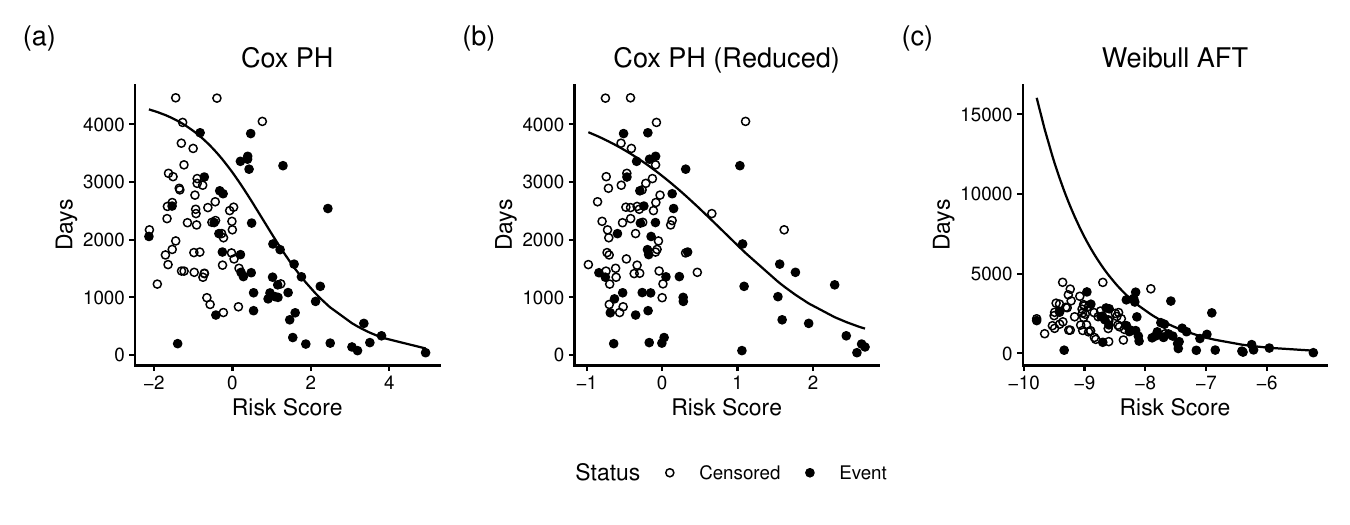}
    \caption{
    Prediction accuracy evaluation using the PBC dataset across three models: 
    (1) a Cox model with all covariates, 
    (2) a reduced Cox model including only age and edema, and
    (3) a Weibull AFT model. 
    {The test set contains 104 participants.}
    The outcome is time to death. 
    {Dots represent events, circles indicate censored observations, and solid lines denote the model-derived time summaries.}
    }
    \label{fig:1}
\end{figure}

By running the two summary functions, we obtain Table~\ref{tab:metrics_comparison_rc} and Figure~\ref{fig:1}. 
Table~\ref{tab:metrics_comparison_rc} summarizes the model evaluation metrics, while Figure~\ref{fig:1} visualizes  predicted mean event times across models and subjects with observed events. 
{From Table~\ref{tab:metrics_comparison_rc}, the reported explained-variation, discrimination, and Brier-score summaries favor the full Cox model over the reduced Cox model. Their pseudo-$R^2$ values are 0.28 and 0.13, respectively, and their Brier scores are 0.11 and 0.17.}
{The full Cox model has a higher pseudo-$R^2$ than the Weibull AFT model (0.28 versus 0.02), whereas their reported C-indices, Brier scores, and AUCs are similar. The Weibull AFT fit has lower $R^2$ (0.11 versus 0.33) and substantially lower $L^2$ (0.14 versus 0.84), indicating less explained variation and greater scope for linear recalibration of its time predictions. \icirev{ICI values are similar across the three models.} These results illustrate that the metrics capture complementary aspects of predictive performance. Similar discrimination and probability prediction error at a given horizon can coexist with substantial differences in explained variation and the adequacy of survival-time predictions.}

\subsection{Competing Risks Example: Framingham Heart Study (FHS)}

For the competing risks example, we analyze data from the Framingham Heart Study (FHS), a longitudinal cohort designed to investigate the etiology of cardiovascular disease (CVD) among residents of Framingham, Massachusetts. The dataset includes 4434 participants examined across three visits approximately six years apart (1956–1968), with laboratory and clinical measurements collected at each visit. 
{We focus on hypertension as the event of interest and death as the competing event.} {Individuals with prevalent hypertension at the first examination are excluded. The prediction origin is the prespecified third examination: participants must attend that examination, remain free of hypertension at that time, have positive remaining follow-up, and have complete third-examination covariates. Predictors are taken from that examination, and follow-up starts at each participant's actual third-examination date. The analytic cohort contains 1041 participants, divided into 694 training and 347 test participants. Over the full observed follow-up, there are 399 hypertension events (38.3\%) and 99 competing deaths (9.5\%), with a median follow-up of 11.79 years from the third examination.} We include sex, age, serum total cholesterol, systolic and diastolic blood pressure, smoking status, cigarettes per day, BMI, diabetes status, heart rate, serum glucose, and education level.

\subsubsection{Fit Survival Models}

To illustrate the use of \pkg{PAmeasures} for prediction performance evaluation under competing risks, we fit four models for comparison:
\begin{enumerate}
    \item Fine–Gray model with all covariates,
    \item Fine–Gray model with reduced covariates (sex, age, serum total cholesterol, and {diastolic blood pressure}),
    \item Cause-specific hazard (CSH) Weibull AFT model, and
    \item CSH Weibull AFT model with a fixed scale parameter ($\text{scale} = 0.1$).
\end{enumerate}

\noindent\begin{minipage}{\linewidth}
\begin{lstlisting}[caption={Fitting competing risks models based on FHS data.},label=code_cr_fit, basicstyle=\fontsize{8}{10}\selectfont\ttfamily]
## model 1
m.fg1 <- crr(train_df$time, train_df$status, train_df[, covs, drop = FALSE])
## model 2
m.fg2 <- crr(train_df$time, train_df$status, train_df[, covs2, drop = FALSE])
## model 3
m.aft1 <- survreg(Surv(time, status==1) ~., data = train_df, x = T, dist="weibull")
m.aft2 <- survreg(Surv(time, status==2) ~., data = train_df, x = T, dist="weibull")
## model 4
m.aft3 <- survreg(Surv(time, status==1) ~., scale = 0.1, data = train_df, x = T, dist="weibull")
m.aft4 <- survreg(Surv(time, status==2) ~., scale = 0.1, data = train_df, x = T, dist="weibull")
\end{lstlisting}
\end{minipage}

\subsubsection{Apply Prediction Module}

For competing risks data, \pkg{PAmeasures} provides a unified function for generating subject-level CIF predictions (see Table~\ref{tab:cif} for details):

\begin{itemize}
  \item {\code{pa\_predict\_cif()}}: Computes subject-specific CIFs for a prespecified event of interest across multiple model types, including cause-specific hazard Cox models, cause-specific hazard AFT models (Weibull, log-normal, log-logistic), Fine–Gray models, and competing risks random survival forests.
\end{itemize}

In this step, we generate prediction objects containing each subject's estimated CIF and corresponding linear predictors. After obtaining the predicted CIFs, we combine the model-specific prediction objects into a single list for subsequent performance evaluation.

\noindent\begin{minipage}{\linewidth}
\begin{lstlisting}[caption={Generate predicted CIF.},label=code_cr_pred, basicstyle=\fontsize{8}{10}\selectfont\ttfamily]
## Generate predicted CIF
pred1 <- pa_predict_cif(fg_model = m.fg1, newdata = test_df, covs = covs, tau = 4380)
pred2 <- pa_predict_cif(fg_model = m.fg2, newdata = test_df2, covs = covs2, tau = 4380)
pred3 <- pa_predict_cif(model1 = m.aft1, model2 = m.aft2, newdata = test_df, covs = covs, tau = 4380)
pred4 <- pa_predict_cif(model1 = m.aft3, model2 = m.aft4, newdata = test_df, covs = covs, tau = 4380)

## Combine predictions for the following metric computation
mods_cr <- list(
  FG = pred1,
  FG.Reduced = pred2,
  CSH.AFT = pred3,
  CSH.AFT.FIX = pred4
)

\end{lstlisting}
\end{minipage}

\subsubsection{Performance Evaluation Module}

For performance evaluation, users can supply CIFs generated from the built-in modeling functions or external predictions. The following function computes a comprehensive set of performance metrics (see Table~\ref{tab:cr-summary} for details):

\begin{itemize}
  \item {\code{pa\_summarize\_cr()}}: Calculates a comprehensive collection of prediction performance metrics for competing risks data, including {the generalized $R^2$ components and their pseudo-$R^2$ summary}, C-index, Brier score, time-dependent AUC, and {ICI}.
\end{itemize}

Similar to the right-censored example, we supply the combined prediction list to the summary and plotting functions.
{We set both the prediction horizon $\tau$ and the evaluation time $t^*$ to 4380 days (12 years from each participant's third examination).}
{To illustrate the package\textquotesingle s Cox-based censoring estimation option, we compute IPCW weights for the generalized $R^2$ measures using a Cox model without covariates fitted to the original test-set follow-up.}
For visualization, we use {\code{pa\_plot\_summary()}}, specifying plot titles, event labels, prediction horizon, and risk-score inversion where needed. 
{We randomly select the same 200 test participants for all four panels to display prediction patterns.}

\noindent\begin{minipage}{\linewidth}
\begin{lstlisting}[caption={Summarize and visualize model performance for competing risks.},label=code_cr_eval, basicstyle=\fontsize{8}{10}\selectfont\ttfamily]
pa_summarize_cr(mods_cr, event_type = 1, tau = 4380, t_star = 4380,
  censoring = "cox", censor_covariates = NULL,
  metrics = c("r_square", "l_square", "pseudo_r2",
              "c_index", "brier_score", "td_auc", "ici"))
pa_plot_summary(
  mods_cr,
  titles = c("Fine\u2013Gray", "Fine\u2013Gray (Reduced)", 
             "CSH Weibull AFT", "CSH Weibull AFT (Scale = 0.1)"),
  invert_linear = c(FALSE, FALSE, TRUE, TRUE),
  label_name = c("Censored", "Event of interest", "Competing event"),
  ncol = 2, sample_size = 200, restrict_time = 4380, seed = 1234567
)
\end{lstlisting}
\end{minipage}

\begin{figure}
    \centering
    \includegraphics[width=1\linewidth]{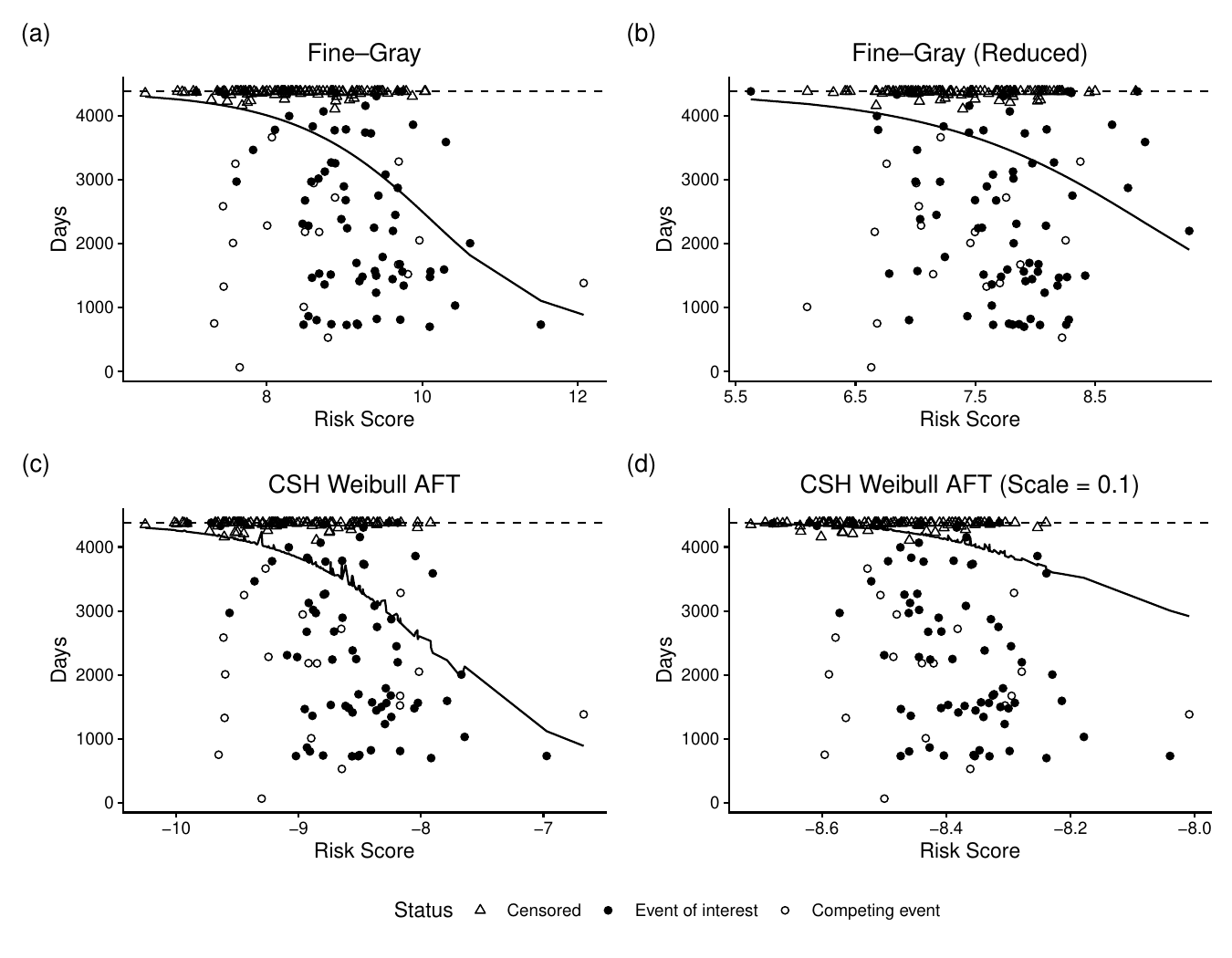}
    \caption{{FHS example: predictions for incident hypertension, with death as the competing event, from each participant's actual third-examination date. Panels (a) and (b) use Fine–Gray models with full and reduced covariate sets; panels (c) and (d) use CSH Weibull AFT models with an estimated scale and a scale fixed at 0.1, respectively. The same random subset of 200 test participants is shown in all panels. Filled circles mark hypertension events, open circles mark deaths, and triangles mark censored observations; times are capped at 4380 days. The solid curve shows predicted restricted mean event times through 12 years, and the dashed line marks that horizon.}}
    \label{fig:2}
\end{figure}

Table~\ref{tab:metrics_comparison_cr} summarizes the model evaluation metrics. {Figure~\ref{fig:2} compares predicted restricted mean event times with observed follow-up times across the four models.}
{The full Fine–Gray and estimated-scale CSH Weibull AFT models have similar Brier scores (0.20), AUCs (0.74), and pseudo-$R^2$ values (0.08). The reduced Fine–Gray model has a lower pseudo-$R^2$ (0.02), a higher Brier score (0.22), and a lower AUC (0.66).}

{The two CSH Weibull AFT specifications have similar $R^2$ (0.09), C-indices (0.71), Brier scores (0.20), and AUCs (0.74). However, the fixed-scale fit has lower $L^2$ (0.54 versus 0.84) and pseudo-$R^2$ (0.05 versus 0.08), together with \icirev{a higher ICI (0.09 versus 0.04)}. These results illustrate that similar discrimination and probability prediction error can coexist with differences in calibration.}

\subsection{Sample Design Example: Case-Cohort Study in the German Breast Cancer Study Group (GBSG)}

For the sampling‐based design example, we illustrate the case-cohort setting using data from the German Breast Cancer Study Group (GBSG).
Between July~1984 and December~1989, a total of 720 patients with primary node-positive breast cancer were recruited into a $2 \times 2$ factorial trial to evaluate the effectiveness of three versus six cycles of chemotherapy and the additional hormonal treatment with tamoxifen. 
After excluding patients with missing data on standard prognostic variables, 686 patients remain for analysis. 
The median follow-up time is 2.97~years, and the outcome of interest is recurrence-free survival. 
Covariates include age, hormonal therapy, menopausal status, tumor size, tumor grade, number of positive lymph nodes, progesterone receptor level, and estrogen receptor level.

\subsubsection{Apply Weighting Module and Fit Survival Models}

For case-cohort and nested case-control designs, the \pkg{PAmeasures} package provides two functions for generating subject-level sampling weights (see Tables~\ref{tab:survival_eval_casecohort_cc} and~\ref{tab:survival_eval_casecohort_ncc} for details):
\begin{itemize}
  \item {\code{pa\_case\_cohort\_weights()}}: Computes subject-level sampling weights for unstratified or stratified case-cohort designs.
  \item {\code{pa\_nested\_case\_control\_weights()}}: Computes subject-level sampling weights for unmatched or matched nested case-control designs.
\end{itemize}

In this example, we consider a case-cohort sample with a 10\% subcohort to demonstrate prediction assessment under a complex sampling design. 
{The phase-one training and test sets contain 457 and 229 participants. After including all cases and the random subcohort within each split, the training case-cohort sample contains 226 participants and the evaluation sample contains 107.}
We fit two Cox models for comparison:
\begin{enumerate}
    \item a weighted Cox model, fitted to the case-cohort sample using the computed design-based sampling weights, and
    \item an unweighted Cox model, fitted to a simple random sample of the same size as the case-cohort sample.
\end{enumerate}

\noindent\begin{minipage}{\linewidth}
\begin{lstlisting}[caption={Compute case-cohort weights and fit weighted vs.\ unweighted Cox models.},label=code_cc_fit, basicstyle=\fontsize{8}{10}\selectfont\ttfamily]
## Design weights on the complete phase-one splits
train_df$weights <- pa_case_cohort_weights(time = train_df$time, status = train_df$status,
                              subcohort = train_df$subco)
test_df$weights <- pa_case_cohort_weights(time = test_df$time, status = test_df$status,
                             subcohort = test_df$subco)
cc_train <- train_df[train_df$subco | train_df$status == 1, ]
cc_test <- test_df[test_df$subco | test_df$status == 1, ]
cc_train2 <- train_df[sample(seq_len(nrow(train_df)), nrow(cc_train)), ]
## Align evaluation weights with the time-sorted prediction subjects
cc_test <- cc_test[order(cc_test$time), ]
test_weights <- cc_test$weights
m.km <- survfit(Surv(time, 1 - status) ~ 1, data = train_df)
## Exclude identifiers and design variables from model predictors
model_cols <- c("time", "status", covs)
fit_cox1 <- coxph(Surv(time, status) ~ ., data = cc_train[, model_cols],
                  weights = cc_train$weights, x = TRUE, y = TRUE)
fit_cox2 <- coxph(Surv(time, status) ~ ., data = cc_train2[, model_cols],
                  x = TRUE, y = TRUE)
\end{lstlisting}
\end{minipage}

\subsubsection{Apply Prediction Module}

Using the same prediction functions as in the right‐censored example (Section \ref{sec: RC example}), we generate predicted mean survival times and linear predictors for the test set.

\noindent\begin{minipage}{\linewidth}
\begin{lstlisting}[caption={Generate predicted values for a case-cohort study and combine them for evaluation.},label=code_cc_pred, basicstyle=\fontsize{8}{10}\selectfont\ttfamily]
## Generate predicted survival probabilities
pred1 <- pa_predict_coxph(model = fit_cox1, covs = covs, new_data = cc_test)
pred2 <- pa_predict_coxph(model = fit_cox2, covs = covs, new_data = cc_test)

## Combine predictions for the following metric computation
mods <- list(
  Cox.cc = pred1,
  Cox.random = pred2
)
\end{lstlisting}
\end{minipage}

\subsubsection{Performance Evaluation Module}

{Given prediction objects and aligned sampling weights, the following function summarizes performance under case-cohort and nested case-control designs (Table~\ref{tab:two-phase-summary}). Tables~\ref{tab:survival_eval_casecohort_cc} and~\ref{tab:survival_eval_casecohort_ncc} describe the weight interfaces and the single-model evaluator:}
\begin{itemize}
  \item {\code{pa\_sample\_design()}}: For sample design models, computes weighted performance metrics including {the Li--Wang generalized $R^2$ components and their pseudo-$R^2$ summary}, Harrell's C-index, Uno's C-index, Brier score, time-dependent AUC, and {ICI} at a user-specified evaluation horizon. {For Harrell's and Uno's C-indices, tied prediction scores receive half credit, following the convention implemented in \pkg{survival} \cite{survival-package}.}
\end{itemize}

In this example, we pass the list of prediction objects to the summary and plotting functions for model prediction performance assessment. 
{For the summary table, we supply the sampling weights and a censoring Kaplan--Meier estimate fitted to the complete phase-one training set. This estimate is shared by the generalized $R^2$ measures, Brier score, and time-dependent AUC.}
For visualization, similar to the right-censored example (Section \ref{sec: RC eval}), we provide the list containing predicted results for the two models and specify other corresponding settings.

\noindent\begin{minipage}{\linewidth}
\begin{lstlisting}[caption={Summarize and visualize model performance under a case-cohort design.},label=code_cc_eval, basicstyle=\fontsize{8}{10}\selectfont\ttfamily]
pa_sample_design(models = mods, km_cens = m.km,
  case_weights = test_weights,
  metrics = c("r_square", "l_square", "pseudo_r2",
              "harrell_c", "uno_c", "brier_score",
              "td_auc", "ici"))

pa_plot_summary(
  data_list = mods,
  titles    = c("Cox (Case-cohort)", "Cox (Random sample)"),         
  invert_linear = c(FALSE, FALSE) 
)
\end{lstlisting}
\end{minipage}

\begin{figure}
    \centering
    \includegraphics[width=1\linewidth]{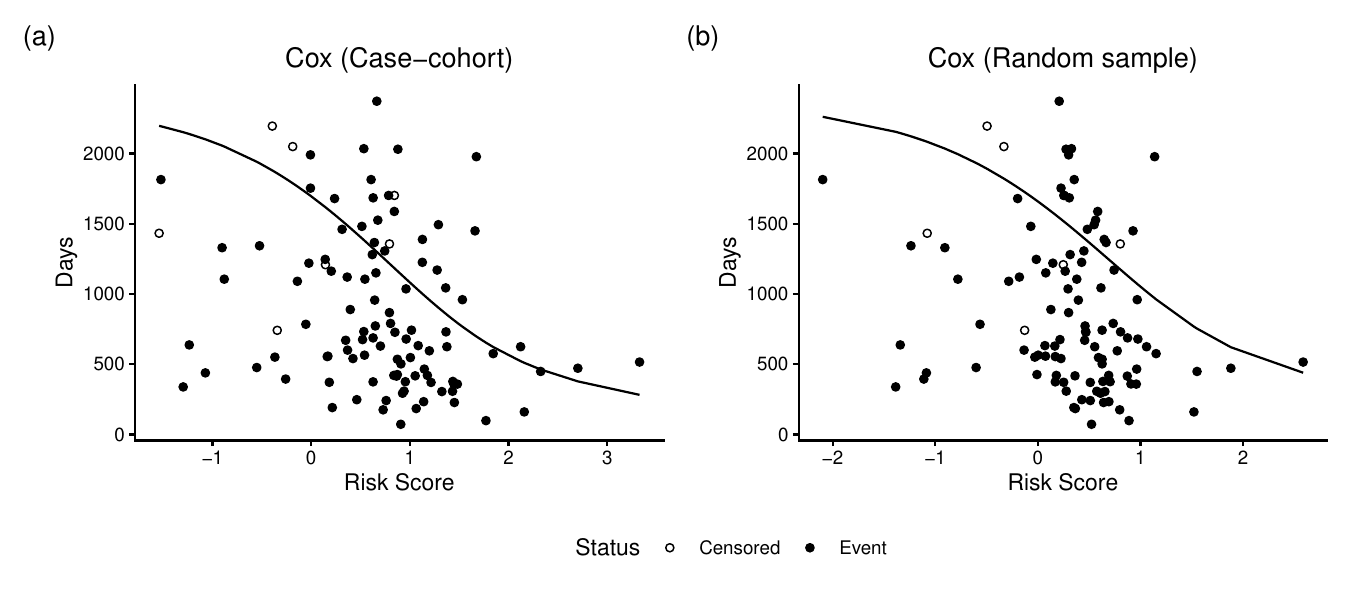}
    \caption{Prediction accuracy evaluation using the GBSG dataset across two models: 
    (1) a weighted Cox model fitted to the case-cohort data, and
    (2) an unweighted Cox model fitted to a randomly selected sample.
    {The models are evaluated on the same 107 case-cohort test participants.}
    The outcome is {recurrence-free survival}. 
    {Dots represent events, circles indicate censored observations, and solid lines denote the model-derived time summaries.}}
    \label{fig:3}
\end{figure}

Table \ref{tab:metrics_comparison_cc} and Figure \ref{fig:3} present the model evaluation metrics and the predicted mean event times across models. 
{In this sampled cohort, most reported metrics favor the weighted case-cohort fit. Harrell's C-index is 0.73 versus 0.69, the Brier score is 0.15 versus 0.17, and AUC is 0.78 versus 0.71. The case-cohort fit also has a higher $L^2$ (0.87 versus 0.82) and a lower ICI (0.04 versus 0.09). The two models have similar $R^2$ (0.04) and pseudo-$R^2$ (0.03). Both models explain little variation in event times despite their moderate discrimination.}
This workflow generalizes directly to other sampling-based designs: compute sampling weights, fit weighted models, generate predictions, and use the same evaluation functions for performance assessment.

\section{Discussion}
The \pkg{PAmeasures} package provides a unified framework for evaluating survival prediction performance across a range of outcome structures and sampling designs. Unlike existing packages that typically focus on selected measures or data settings, \pkg{PAmeasures} brings together measures of discrimination, calibration, and overall prediction accuracy, including the Li--Wang generalized $R^2$ framework and its scalar pseudo-$R^2$ summary. We review the definitions, interpretations, and limitations of these measures and use simulation studies to illustrate their complementary strengths and limitations under varying predictor effects, model specifications, censoring levels, sample sizes, and evaluation horizons. We further demonstrate their implementation for right-censored data, competing risks, and complex sampling designs through step-by-step real-data examples with sample code. Detailed documentation of the package functions and their arguments is also provided.




Another potential application of \pkg{PAmeasures} is to assess the predictive importance of individual variables or groups of variables. By comparing prediction performance measures across models with and without selected predictors, researchers can evaluate their incremental contributions to discrimination, calibration, and overall prediction accuracy. Such comparisons may also inform variable selection and model refinement.


Despite its broad applicability, \pkg{PAmeasures} does not yet accommodate certain complex survival data structures, such as left-truncated and right-censored data. A major challenge in this setting is the empty-set problem, where early risk sets may contain few or no subjects because individuals enter the study only after surviving beyond their truncation times. Consequently, quantities such as the survival function $S(t)$ may be difficult to estimate reliably at early times, affecting prediction performance measures that rely on risk-set information or inverse probability weighting. Zhang et al. \cite{zhang2021prediction} extended the Li--Wang pseudo-$R^2$ to left-truncated and right-censored data using truncation-adjusted weights. However, their estimator may still encounter difficulties when early risk sets are sparse or empty. Addressing this challenge remains an important direction for future methodological development. Other potential extensions of \pkg{PAmeasures} include developing and implementing prediction performance measures for competing risks under complex designs such as case-cohort and nested case-control designs, as well as enhancing visualization tools and supporting additional survival data structures.


\bmsection*{Acknowledgments}

\bmsection*{Financial disclosure}

None reported.

\bmsection*{Conflict of interest}

The authors declare no potential conflicts of interest.

\bmsection*{Supporting information}

Complete reproducible scripts for all analyses are available on GitHub at: \url{https://github.com/Larryzza/PAmeasures}.

\clearpage
\newpage

\begin{table}
\centering
\caption{{Availability of selected performance evaluation metrics across selected packages.} The table summarizes which survival evaluation metrics are implemented in several R packages. Metrics are organized by data type, including right-censored, competing risks, case-cohort, and nested case-control designs. The symbol $\times$ indicates that the corresponding package provides an implementation of the metric. Citations for each metric are provided in the main text.} 
\label{tab:metrics_combined}
\resizebox{\textwidth}{!}{%
\begin{tabular}{@{} p{6cm} c c c c c c c @{}}
\toprule
 & \multicolumn{7}{c}{\textbf{Packages}} \\ 
\cmidrule(lr){2-8}  
\textbf{Metric} & PAmeasures & survival & survcomp & survAUC & SurvMetrics & pec & timeROC \\
\midrule

\multicolumn{8}{l}{\emph{Right-Censored Data}} \\

{Pseudo-$R^2$} & $\times$ &  &  &  &  &  &  \\
C-index & $\times$ & $\times$ & $\times$ & $\times$ & $\times$ & $\times$ &  \\
Brier Score & $\times$ & $\times$ & $\times$ &  & $\times$ & $\times$ &  \\
Time-Dependent AUC & $\times$ &  & $\times$ & $\times$ &  &  & $\times$ \\
{ICI} & $\times$ & & & & & & \\

\midrule
\multicolumn{8}{l}{\emph{Right-Censored Competing Risks Data}} \\

{Pseudo-$R^2$} & $\times$ &  &  &  &  &  &  \\
C-index & $\times$ & $\times$ &  &  &  & $\times$ &  \\
Brier Score & $\times$ &  &  &  &  & $\times$  &   \\
Time-Dependent AUC & $\times$ &  &  &  &   &   & $\times$  \\
{ICI} & $\times$ & & & & & & \\

\midrule
\multicolumn{8}{l}{\emph{Right-Censored Case-Cohort Data}} \\
{Pseudo-$R^2$} & $\times$ &  &  &  &  &  &  \\
C-index & $\times$ &  &  &  &  &  &  \\
Brier Score & $\times$ &  &  &  &  &  &   \\
Time-Dependent AUC & $\times$ &  &  &  &   &  &  \\
{ICI} & $\times$ & & & & & & \\

\midrule
\multicolumn{8}{l}{\emph{Right-Censored Nested Case-Control Data}} \\
{Pseudo-$R^2$} & $\times$ &  &  &  &  &  &  \\
C-index & $\times$ &  &  &  &  &  &  \\
Brier Score & $\times$ &  &  &  &  &  &   \\
Time-Dependent AUC & $\times$ &  &  &  &   &  &  \\
{ICI} & $\times$ & & & & & & \\

\bottomrule
\end{tabular}
}
\label{tbl: summary}
\end{table}

\begin{table}
\centering
\caption{{Comparison of the selected performance metrics across three survival models:} 
    (1) a Cox model with all covariates, 
    (2) a reduced Cox model including only age and edema, and
    (3) a Weibull AFT model. 
    {AUC, Brier score, and ICI are evaluated at approximately 1829 days. The remaining measures are based on the full observed follow-up. Results are evaluated on 104 test participants.}
    The outcome of interest is time to death. }
\label{tab:metrics_comparison_rc}
\begin{tabular}{lccc}
\toprule
\textbf{Metric} & \textbf{Cox} & \textbf{Cox (Reduced)} & \textbf{Weibull AFT} \\
\midrule
{$R^2$} & {0.33} & {0.19} & {0.11} \\
{$L^2$} & {0.84} & {0.70} & {0.14} \\
{Pseudo-$R^2$} & {0.28} & {0.13} & {0.02} \\
Harrell's C-index & {0.85} & {0.68} & {0.85} \\
Uno's C-index & {0.79} & {0.66} & {0.79} \\
Brier Score & {0.11} & {0.17} & {0.11} \\
Time-dependent AUC & {0.92} & {0.72} & {0.92} \\
{ICI} & {0.06} & {0.05} & {0.05} \\
\bottomrule
\end{tabular}
\end{table}

\begin{table}
\centering
\caption{Comparison of performance metrics across competing risk models: 
    (1) Fine–Gray model with all covariates,
    (2) Fine–Gray model with reduced covariates,
    (3) CSH Weibull AFT model, and
    (4) CSH Weibull AFT model with a fixed scale parameter ($\text{scale} = 0.1$). 
    {All metrics use a 12-year evaluation horizon (4380 days). The test set contains 347 participants.}
    The outcome is time to hypertension, with death as the competing event.}
\label{tab:metrics_comparison_cr}
\resizebox{\textwidth}{!}{%
\begin{tabular}{lcccc}
\toprule
\textbf{Metric} & \textbf{Fine–Gray} & \textbf{Fine–Gray (Reduced)} & \textbf{CSH Weibull AFT} & \textbf{CSH Weibull AFT ($\text{scale} = 0.1$)} \\
\midrule
{$R^2$} & {0.10} & {0.02} & {0.09} & {0.09} \\
{$L^2$} & {0.86} & {0.82} & {0.84} & {0.54} \\
{Pseudo-$R^2$} & {0.08} & {0.02} & {0.08} & {0.05} \\
C-index & {0.71} & {0.64} & {0.71} & {0.71} \\
Brier Score & {0.20} & {0.22} & {0.20} & {0.20} \\
Time-dependent AUC & {0.74} & {0.66} & {0.74} & {0.74} \\
{ICI} & {0.04} & {0.04} & {0.04} & {0.09} \\
\bottomrule
\end{tabular}
}
\end{table}

\begin{table}
\centering
\caption{
Comparison of performance metrics across two models: 
(1) a weighted Cox model fitted to the case-cohort data, and 
(2) an unweighted Cox model fitted to a randomly selected sample. 
{AUC, Brier score, and ICI are evaluated at 687 days. The remaining measures are based on the full observed follow-up. The test set contains 107 case-cohort participants.} The outcome is {recurrence-free survival}.
}
\label{tab:metrics_comparison_cc}
\begin{tabular}{lcc}
\toprule
\textbf{Metric} & \textbf{Cox (Case-cohort)} & \textbf{Cox (Random sample)} \\
\midrule
{$R^2$} & {0.04} & {0.04} \\
{$L^2$} & {0.87} & {0.82} \\
{Pseudo-$R^2$} & {0.03} & {0.03} \\
Harrell's C-index & {0.73} & {0.69} \\
Uno's C-index & {0.73} & {0.72} \\
Brier Score & {0.15} & {0.17} \\
Time-dependent AUC & {0.78} & {0.71} \\
{ICI} & {0.04} & {0.09} \\
\bottomrule
\end{tabular}
\end{table}

\clearpage
\newpage

\appendix
\setcounter{page}{1}
\renewcommand{\thetable}{A\arabic{table}}

\setcounter{table}{0}  
\section{Summary Tables of Package Functions and  Arguments}

In this section, we provide summary tables that list {selected} functions provided in {\pkg{PAmeasures}}. For each function, we describe the purpose of its arguments and how they should be used.

\begin{table}[!ht]

\caption{Functions for generating survival predictions in \pkg{PAmeasures}.}
\centering
\begin{tabularx}{\textwidth}{lX}  
  \toprule
  Function name & Basic description \\
  \midrule
  \code{{pa\_predict\_coxph}} & {Predicts survival probabilities and mean survival times from a fitted Cox proportional hazards model.} \\
  \code{{pa\_predict\_survreg}} & {Predicts survival probabilities and mean survival times from a fitted parametric survival regression model.}\\
  \midrule
  \multicolumn{2}{l}{\emph{Arguments for \code{{pa\_predict\_coxph}}}} \\
  \code{{model}} & A fitted Cox proportional hazards model of class \code{coxph}. \\
  \code{{covs}} & A character vector specifying the covariate names used in the model. \\
  \code{tau} & (Optional) A numeric value specifying a truncation time for evaluating survival predictions. Default is {\(10^{11}\)}. \\
  \code{new\_data} & {Data used for prediction. Defaults to the training data.} \\
  \code{predict} & (Optional) When TRUE {(default)}, returns a list containing predicted times, observed times, status indicators, and predicted survival probabilities
over observed survival times. When FALSE, returns {$R^2$, $L^2$, and pseudo-$R^2$}. \\
  \midrule
  \multicolumn{2}{l}{\emph{Arguments for \code{{pa\_predict\_survreg}}}} \\
  \code{{model}} & An object of class \code{survreg} representing a fitted parametric survival regression model. \\
  \code{{covs}} & A character vector specifying the covariate names used in the model. \\
  \code{tau} & (Optional) A numeric value specifying a truncation time for evaluating survival predictions. Default is {\(10^{11}\)}. \\
  \code{new\_data} & (Optional) {Data used for prediction. Defaults to the training data.} \\
  \code{predict} & (Optional) When TRUE {(default)}, returns a list containing predicted times, observed times, status indicators, and predicted survival probabilities
over observed survival times. When FALSE, returns {$R^2$, $L^2$, and pseudo-$R^2$}. \\
  \bottomrule
\end{tabularx}

\label{tab: rc pred}
\end{table}

\begin{table}[!ht]
\caption{Function for summarizing survival model performance across multiple fitted models in \pkg{PAmeasures}.}
\centering
\begin{tabularx}{\textwidth}{lX}
  \toprule
  Function name & Basic description \\
  \midrule
  \code{{pa\_summarize}} &
  {Computes selected performance metrics for multiple survival models under right censoring and returns a comparison table.} \\
  \midrule

  \multicolumn{2}{l}{\emph{Arguments for \code{{pa\_summarize}}}} \\

  \code{models} &
  A \textbf{named list} where each element is a {prediction object}.  
  Each prediction object contains:
  \begin{itemize}
    \item \code{times} — numeric vector of observed follow-up times.
    \item \code{surv\_prob} — \(n \times {n}\) matrix or data frame of predicted survival probabilities on a common {observed-time} grid.
    \item \code{status} — event indicator (1 = event, 0 = censored).
    \item \code{pred} — (optional) predicted mean survival time.
  \end{itemize}
  {If \code{pred} is provided, the generalized $R^2$ components, their pseudo-$R^2$ summary, and the concordance measures are computed using it.} \\

  \code{metrics} &
  Optional character vector specifying which metrics to compute. \\

  \code{t\_star} &
  Time point for evaluating the Brier score, AUC, ICI, and fixed-time generalized $R^2$ measures.  
  Default: median observed {follow-up} time. \\

  \code{tau} &
  Maximum time horizon for computing the generalized $R^2$ components, their pseudo-$R^2$ summary, and {Uno\textquotesingle s C-index}  
  (default: {\(10^{11}\)}). \\

  \code{digits} &
  Integer controlling rounding of metric values (default = 2). \\
  {\code{calibration\_args}} &
  {Optional calibration settings, e.g., \code{list(nk = 5)}.} \\
  \bottomrule
\end{tabularx}

\label{tab:surv-summary}
\end{table}

\begin{table}
\caption{Function for arranging multiple prediction plots in \pkg{PAmeasures}.}
\centering
\begin{tabularx}{\textwidth}{lX}
  \toprule
  Function name & Basic description \\
  \midrule
  \code{{pa\_plot\_summary}} &
  Arranges multiple prediction plots into a multi-panel layout with letter tags. The function collects a single shared legend and applies global styling (titles, axis labels, legend options) across panels.\\
  \midrule

  \multicolumn{2}{l}{\emph{Arguments for \code{{pa\_plot\_summary}}}} \\

  \code{data\_list} &
  List of {prediction objects}, one per panel.  
  Each {object} must contain:
  \code{linear.pred}, \code{pred}, \code{times}, and \code{status}. \\

  \code{titles} &
  Optional character vector of panel titles, same length as \code{data\_list}.  
  If \code{NULL}, defaults to ``Panel 1'', ``Panel 2'', etc. \\

  \code{plot\_fun} &
  Function used to generate a single panel plot (default = \code{{pa\_plot\_pred}}). \\

  \code{ncol} &
  Number of columns in the panel layout (default = 2). \\

  \code{tag\_levels} &
  Style of panel tags: one of \code{"a"}, \code{"A"}, \code{"1"}, \code{"i"}, or \code{"I"}. \\

  \code{invert\_linear} &
  Logical or logical vector controlling inversion of \code{linear.pred}.  
  If of length 1, it is recycled to all panels. \\

  \code{xlab}, \code{ylab} &
  Axis labels applied to all panels.  
  Defaults: \code{"Risk Score"} (x-axis) and \code{"Days"} (y-axis). \\

  \code{label\_name} &
  Character vector of labels for the \code{status} legend  
  (e.g., \code{c("censored", "event")}). \\

  \code{levels} &
  Numeric vector specifying the ordering of \code{status} levels. \\

  \code{shape\_style} &
  Numeric vector of plotting symbols for censoring/event status. \\

  \code{legend\_name} &
  Character string specifying the legend title (default = \code{{"Status"}}). \\

  \code{sample\_size} &
  Numeric. If specified, subsamples the number of points plotted in each panel. \\

  {\code{restrict\_time}} &
  {Optional time limit for plotting observed follow-up, with a dashed reference line (default = \code{NULL}).} \\

  \code{seed} &
  Optional random seed used when sampling points. \\
  \bottomrule
\end{tabularx}

\label{tab:summary-pred-plot}
\end{table}

\begin{table}
\caption{Function for generating CIF predictions in \pkg{PAmeasures}.}
\centering
\begin{tabularx}{\textwidth}{lX}  
  \toprule
  Function name & Basic description \\
  \midrule
  \code{{pa\_predict\_cif}} & Calculates CIF predictions for individual subjects across multiple types of competing risks models. \\
  \midrule
  \multicolumn{2}{l}{\emph{Arguments for \code{{pa\_predict\_cif}}}} \\
  \multicolumn{2}{l}{\textbf{Required model input — choose exactly one type:}}\\
  \textbullet\  Cause-specific hazards (Cox or parametric) &
  Provide \textbf{both} \texttt{model1} (target cause) and \texttt{model2} (competing causes). Each must be a \texttt{coxph} or \texttt{survreg} object. \\
  \texttt{model1} & Fitted model for the target cause (\texttt{coxph} or \texttt{survreg}). \\
  \texttt{model2} & Fitted model for the competing causes (\texttt{coxph} or \texttt{survreg}). \\
  \textbullet\  Fine–Gray & Provide \texttt{fg\_model} only. Fine–Gray model object (\texttt{crr} from the \texttt{cmprsk} package). \\
  \textbullet\  Random forest & Provide \texttt{cr\_model} only. Competing-risks random forest model object. \\
  \midrule
  \multicolumn{2}{l}{\textbf{Additional arguments}}\\
  \code{newdata} &  A data frame containing observed event times (\code{time}), event indicators (\code{status}), {and the covariates in \code{covs}}. \\
  \code{event.type} & The event type of interest for which CIF is to be predicted. \\
  \code{tau} & The maximum time horizon for prediction. \\
   \code{covs} & A character vector specifying the names of the covariates used in the model.\\
  \bottomrule
\end{tabularx}

\label{tab:cif}
\end{table}
  
\begin{table}
\caption{Function for summarizing performance metrics for competing-risks models in \pkg{PAmeasures}.}
\centering
\begin{tabularx}{\textwidth}{lX}
  \toprule
  Function name & Basic description \\
  \midrule
  \code{{pa\_summarize\_cr}()} &
  {Computes selected performance metrics for multiple competing-risks models and returns a comparison table.} \\
  \midrule

  \multicolumn{2}{l}{\emph{Arguments for \code{{pa\_summarize\_cr}()}}} \\

  \code{models} &
  A \textbf{named list}; each element is a list with components:
  \begin{itemize}
    \item \code{{cif\_pred}} — numeric matrix of predicted CIF values
          (rows = time grid; {first column = time; remaining columns = subjects}).
    \item \code{{times}} — numeric vector of observed event or censoring times.
    \item \code{status} — integer event code  
          (0 = censoring; \code{event\_type} = target cause; other values = competing causes).
  \end{itemize} \\

  \code{metrics} &
  Character vector of metrics to compute, passed to \code{{pa\_survival\_eval\_cr}()}.  
  Use \code{"all"} to request all supported metrics. \\

  \code{t\_star} &
  {Optional evaluation time for the Brier score, AUC, ICI, and fixed-time versions of the generalized $R^2$ components and their pseudo-$R^2$ summary.}  
  Default: median {observed follow-up time}. \\

  \code{tau} &
  {Optional maximum prediction time horizon used for the generalized $R^2$ components, their pseudo-$R^2$ summary, and the C-index.}  
  Default: maximum of the observed times. \\

  {\code{censoring}} &
  {Censoring estimator used for the generalized $R^2$ metrics: \code{"cox"} (default) or \code{"km"}.} \\

  {\code{censor\_covariates}} &
  {Optional numeric censoring-model covariates, with rows aligned to each prediction object's subjects; used with \code{censoring = "cox"}. With \code{NULL}, no covariates enter the censoring model.} \\

  \code{event\_type} &
  Integer code for the cause of interest (passed through to the evaluation function). \\

  \code{digits} &
  Number of decimal places used to round metric values (default = 2). \\
  {\code{calibration\_args}} &
  {Optional calibration settings, e.g., \code{list(bandwidth = 0.05)}.} \\
  \bottomrule
\end{tabularx}

\label{tab:cr-summary}
\end{table}

\begin{table}
\caption{Functions for evaluating survival model performance under case-cohort designs in \pkg{PAmeasures}.}
\centering
\begin{tabularx}{\textwidth}{lX}  
  \toprule
  Function name & Basic description \\
  \midrule
  \code{{pa\_case\_cohort\_weights}} & Computes {sampling weights} for case-cohort designs. \\
  \code{{pa\_evaluate\_two\_phase}} & {Computes sampling-weighted performance metrics for a single survival model.} \\
  \midrule
  \multicolumn{2}{l}{\emph{Arguments for \code{{pa\_case\_cohort\_weights}}}} \\
    \code{time} & A numeric vector representing the observed follow-up time for each individual. \\
    \code{status} & A numeric vector representing the event status, where 1 indicates an event (e.g., death, disease onset) and 0 indicates censoring.\\
    \code{subcohort} & A  logical vector (TRUE/FALSE) indicating whether an individual is part of the subcohort. \\
    \code{strata} & (Optional) factor/character for strata (stratified cc). \\

  \midrule
  \multicolumn{2}{l}{\emph{Arguments for \code{{pa\_evaluate\_two\_phase}}}} \\
  \code{case\_weights} & Numeric vector of {sampling weights} (from \code{{pa\_case\_cohort\_weights}()}). \\
\code{pred\_results} & A prediction object, such as the output of \code{{pa\_predict\_coxph}()}, containing: \newline
\hspace*{1em}• \code{{surv\_prob}} -- predicted survival probabilities over time; \newline
\hspace*{1em}• \code{pred} -- {time predictions, required for the generalized $R^2$ and concordance measures}; \newline
\hspace*{1em}• \code{status} -- indicating event occurrence (1 for event, 0 for censoring); \newline
\hspace*{1em}• \code{times} -- {observed follow-up times in subject order (rows of \code{surv\_prob})}. \\

  \code{{t\_star}} & Time horizon at which to evaluate {the Brier score, AUC, and ICI (default: median observed follow-up)}. \\
  \code{{km\_cens\_fit}} & {Censoring Kaplan--Meier estimate from complete phase-one data, used for IPCW in the generalized $R^2$ measures, Brier score, and time-dependent AUC.} \\
  {\code{tau}} & {Maximum time horizon for the generalized $R^2$ metrics (default = \(10^{11}\)); \code{NULL} uses maximum observed follow-up.} \\
  \code{metrics} & A character string or vector specifying the metrics
to compute. Default: {\code{c("pseudo\_r2", "harrell\_c", "uno\_c", "brier\_score", "td\_auc", "ici")}}. \\ 
  {\code{calibration\_args}} &
  {Optional calibration settings, e.g., \code{list(nk = 5)}.} \\
  \bottomrule
\end{tabularx}
\label{tab:survival_eval_casecohort_cc}
\end{table}

\begin{table}
\caption{Functions for evaluating survival model performance under nested case-control designs in \pkg{PAmeasures}.}
\centering
\begin{tabularx}{\textwidth}{lX}  
  \toprule
  Function name & Basic description \\
  \midrule
  \code{{pa\_nested\_case\_control\_weights}} & Computes inverse-selection weights for NCC designs. \\
   \code{{pa\_evaluate\_two\_phase}} & {Computes sampling-weighted performance metrics for a single survival model.} \\
  \midrule
  \multicolumn{2}{l}{\emph{Arguments for \code{{pa\_nested\_case\_control\_weights}}}} \\
    \code{time} & A numeric vector representing the observed follow-up time for each individual. \\
    \code{status} & A numeric vector representing the event status, where 1 indicates an event (e.g., death, disease onset) and 0 indicates censoring.\\
    {\code{strata}} & {Optional matching strata in the full cohort (default = \code{NULL}); not sampled case-control-set identifiers.} \\
    \code{m} & Positive integer, {number of controls sampled per case}.\\

  \midrule
  \multicolumn{2}{l}{\emph{Arguments for \code{{pa\_evaluate\_two\_phase}}}} \\
  \code{case\_weights} & Numeric vector of {sampling weights} (from \newline\code{{pa\_nested\_case\_control\_weights}()}). \\
\code{pred\_results} & A prediction object, such as the output of \code{{pa\_predict\_coxph}()}, containing: \newline
\hspace*{1em}• \code{{surv\_prob}} -- predicted survival probabilities over time; \newline
\hspace*{1em}• \code{pred} -- {time predictions, required for the generalized $R^2$ and concordance measures}; \newline
\hspace*{1em}• \code{status} -- indicating event occurrence (1 for event, 0 for censoring); \newline
\hspace*{1em}• \code{times} -- {observed follow-up times in subject order (rows of \code{surv\_prob})}. \\

  \code{{t\_star}} & Time horizon at which to evaluate {the Brier score, AUC, and ICI (default: median observed follow-up)}. \\
  \code{{km\_cens\_fit}} & {Censoring Kaplan--Meier estimate from complete phase-one data, used for IPCW in the generalized $R^2$ measures, Brier score, and time-dependent AUC.} \\
  {\code{tau}} & {Maximum time horizon for the generalized $R^2$ metrics (default = \(10^{11}\)); \code{NULL} uses maximum observed follow-up.} \\
  \code{metrics} & A character string or vector specifying the metrics
to compute. Default: {\code{c("pseudo\_r2", "harrell\_c", "uno\_c", "brier\_score", "td\_auc", "ici")}}. \\ 
  {\code{calibration\_args}} &
  {Optional calibration settings, e.g., \code{list(nk = 5)}.} \\
  \bottomrule
\end{tabularx}

\label{tab:survival_eval_casecohort_ncc}
\end{table}

\begin{table}
\caption{Function for summarizing survival model performance under two-phase sampling designs in \pkg{PAmeasures}.}
\centering
\begin{tabularx}{\textwidth}{lX}
  \toprule
  Function name & Basic description \\
  \midrule
  \code{{pa\_sample\_design}} &
  {Computes selected performance metrics for multiple survival models under two-phase sampling designs and returns a comparison table.} \\
  \midrule

  \multicolumn{2}{l}{\emph{Arguments for \code{{pa\_sample\_design}}}} \\

  \code{models} &
  A \textbf{named list}; each element is a {prediction object} represented as a list containing:
  \begin{itemize}
    \item \code{times} — numeric vector of observed follow-up times.
    \item \code{surv\_prob} — \(n \times {n}\) matrix/data frame of predicted survival probabilities on a common {observed-time} grid.
    \item \code{status} — event indicator (1 = event, 0 = censored).
    \item \code{pred} — {time predictions, required when requesting generalized $R^2$ or concordance measures}.
  \end{itemize} \\

  \code{case\_weights} &
  Numeric vector of inverse-inclusion sampling weights for the evaluated subjects, in the same order as each prediction object. \\

  \code{km\_cens} &
  {Censoring Kaplan--Meier estimate from complete phase-one data, used for IPCW in the generalized $R^2$ measures, Brier score, and time-dependent AUC.} \\

  \code{metrics} &
  Character vector of metrics to compute. \\

  \code{t\_star} &
  Optional evaluation time for the Brier score, AUC, and ICI.  
  Default: median observed follow-up time. \\

  \code{tau} &
  Optional maximum time horizon for the generalized $R^2$ components {and} their pseudo-$R^2$ summary (default = {\code{NULL}, using maximum observed follow-up}). \\

  \code{digits} &
  Number of decimal places for rounding metric values (default = 2). \\
  {\code{calibration\_args}} &
  {Optional calibration settings, e.g., \code{list(nk = 5)}.} \\
  \bottomrule
\end{tabularx}

\label{tab:two-phase-summary}
\end{table}

\clearpage\newpage
\section{Weighted Performance Metrics under Sampling Designs}\label{app:weighted_metrics}

\subsection{Weighted C-Index}

Harrell's C-index under sampling \cite{lee2021empirical} can be estimated as
\[
\widehat{C}_W
=\frac{
\sum_{i \ne j}
w_j\,I(Y_i < Y_j)\,I(\eta_i > \eta_j)\,\delta_i
}{
\sum_{i \ne j}
w_j\,I(Y_i < Y_j)\,\delta_i},
\]
where $\eta_i$ denotes the predicted risk score, $\delta_i$ is the event indicator, and $w_i$ is the design-specific inverse-inclusion sampling weight.

\subsection{Weighted Time-Dependent AUC}

{Combining sampling weights with IPCW,}
the time-dependent AUC at horizon~$\tau$ can be estimated as
{
\[
\widehat{\mathrm{AUC}}_W(\tau)
=
\frac{\sum_{i,j}a_i(\tau)b_j(\tau)H(\eta_i,\eta_j)}
{\sum_{i,j}a_i(\tau)b_j(\tau)},
\]
}
{where $a_i(\tau)=w_i\delta_i I(Y_i\le\tau)/\widehat G(Y_i)$ and $b_j(\tau)=w_j I(Y_j>\tau)/\widehat G(\tau)$ combine sampling and censoring weights. Here $\widehat G$ estimates the censoring survival function $G(t)=P(C>t)$, and $H(\eta_i,\eta_j)=I(\eta_i>\eta_j)+\tfrac12 I(\eta_i=\eta_j)$ assigns half credit to tied risk scores. The sums are over sampled individuals, and the marginal censoring weights assume independent censoring.}

\subsection{Weighted Brier Score}

The Brier score under right-censoring and sampling \cite{lee2021empirical} is estimated {using a normalized weighted version} as
\[
\widehat{BS}_W(t)
={\frac{1}{\sum_{i=1}^n w_i}}
\sum_{i=1}^n
w_i
\Big[
\{0-\hat S(t|X_i)\}^2 I(Y_i\le t,\,\delta_i=1)/\hat G(Y_i)
+
\{1-\hat S(t|X_i)\}^2 I(Y_i>t)/\hat G(t)
\Big],
\]
where $\hat S(t|X_i)$ is the model-predicted survival probability at time~$t$, and $\hat G(t)$ denotes the estimated censoring {survival} function. {Here $n$ is the number of sampled individuals used for evaluation.}

\subsection{{Weighted Integrated Calibration Index}}\label{app:ici_sampling}

{For right-censored sampling designs, ICI retains the full-cohort target in Section~\ref{sec:ici_rc}. Let $w_i$ denote the design-specific sampling weight and $\widehat c_{t,w}$ the calibration curve estimated using these weights. The estimator is}
{
\[
\widehat{\mathrm{ICI}}_w(t)=
\frac{\sum_{i=1}^n w_i\left|p_i(t)-\widehat c_{t,w}\{p_i(t)\}\right|}
     {\sum_{i=1}^n w_i}.
\]
}
{To estimate the curve, write $z_i=\log[-\log\{1-p_i(t)\}]$ and fit the Cox calibration model $\lambda(u\mid z_i)=\lambda_0(u)\exp\{f_\beta(z_i)\}$, where $f_\beta$ is a restricted cubic spline. Inverse-probability-weighted Cox estimation uses $w_i$ for both the spline coefficients and baseline cumulative hazard \cite{breslow2007weighted,samuelsen1997pseudolikelihood}, giving}
{
\[
\widehat c_{t,w}\{p_i(t)\}
=1-\exp\!\left[-\widehat\Lambda_{0,w}(t)
                   \exp\{f_{\widehat\beta_w}(z_i)\}\right].
\]
}
{Thus, sampling weights enter both the calibration curve and the final average. Censoring is handled through the survival calibration model. Estimation assumes valid sampling weights with positive inclusion probabilities and an appropriate calibration model with conditionally independent censoring given its predictor. The underlying prediction model need not be a Cox model.}

\subsection[Weighted generalized R2]{{Weighted generalized $R^2$ and its pseudo-$R^2$ summary}}

{The generalized $R^2$ components and their pseudo-$R^2$ summary can also be estimated under sampling-based study designs by combining sampling and censoring weights.}  
Let $w_i$ denote the sampling weight according to the study design.  
{The weighted component estimators, $R_s^2$ and $L_s^2$, are defined as}
{
\begin{align*}
R_s^2 =
\frac{\sum_i w_{pseudo,i}\, [\,\widehat{\mu}^{*(wc)}(X_i) - \overline{Y}^{(w)}\,]^2}
     {\sum_i w_{pseudo,i}\, [\,Y_i - \overline{Y}^{(w)}\,]^2},
\quad
L_s^2 =
\frac{\sum_i w_{pseudo,i}\, [\,Y_i - \widehat{\mu}^{*(wc)}(X_i)\,]^2}
     {\sum_i w_{pseudo,i}\, [\,Y_i - \widehat{\mu}^*(X_i)\,]^2},
\end{align*}
}
where
\[
w_{pseudo,i}
=
\frac{w_i\, \delta_i / \widehat{G}(Y_i-)}
     {\sum_{j=1}^n w_j\, \delta_j / \widehat{G}(Y_j-)},
\qquad
\overline{Y}^{(w)} = \sum_i w_{pseudo,i} Y_i.
\]

{The censoring survival function $\widehat G$ is estimated from the complete phase-one data, whereas the sums are over sampled phase-two participants. The sampling weights $w_i$ adjust for their outcome-dependent inclusion.}

Here, $\widehat{\mu}^*(X_i)$ denotes the predicted outcome from the fitted survival model, 
and $\widehat{\mu}^{*(wc)}(X_i)$ is its linearly corrected version obtained via a weighted least-squares regression of $Y_i$ on $\widehat{\mu}^*(X_i)$ using the weights $w_{pseudo,i}$.

{For the time-restricted version, use the restricted outcomes $\widetilde Y_i$ and $\widetilde\delta_i$ defined in Section~\ref{seq: pseudo R2 horizon}, together with the corresponding restricted mean predictions, retaining the sampling weights $w_i$. Censoring weights are obtained by evaluating the phase-one estimate $\widehat G$ at $\widetilde Y_i-$.}

{The sample generalized $R^2$ and its scalar summary under the sampling design are}
{
\[
R_{G,s}^2=(R_s^2,L_s^2),\qquad R_{P,s}^2=R_s^2L_s^2.
\]
}


\begin{thebibliography}{10}
\providecommand \doibase [0]{http://dx.doi.org/}%

\bibitem{harrell1982evaluating}
Harrell FE, Califf RM, Pryor DB, Lee KL, Rosati RA. Evaluating the yield of
  medical tests. {\it JAMA.} 1982\string;247(18)\string:2543--2546.

\bibitem{uno2011c}
Uno H, Cai T, Pencina MJ, D'Agostino RB, Wei LJ. On the C-statistics for
  evaluating overall adequacy of risk prediction procedures with censored
  survival data. {\it Statistics in Medicine.}
  2011\string;30(10)\string:1105--1117.

\bibitem{pencina2004overall}
Pencina MJ, D'Agostino RB. Overall C as a measure of discrimination in survival
  analysis: model specific population value and confidence interval estimation.
  {\it Statistics in Medicine.} 2004\string;23(13)\string:2109--2123.

\bibitem{heagerty2005survival}
Heagerty PJ, Zheng Y. Survival model predictive accuracy and ROC curves. {\it
  Biometrics.} 2005\string;61(1)\string:92--105.

\bibitem{heagerty2000time}
Heagerty PJ, Lumley T, Pepe MS. Time-dependent ROC curves for censored survival
  data and a diagnostic marker. {\it Biometrics.}
  2000\string;56(2)\string:337--344.

\bibitem{crowson2016assessing}
Crowson CS, Atkinson EJ, Therneau TM. Assessing calibration of prognostic risk
  scores. {\it Statistical Methods in Medical Research.}
  2016\string;25(4)\string:1692--1706.
\newblock \href {\doibase 10.1177/0962280213497434} {doi:
  10.1177/0962280213497434}

\bibitem{austin2020graphical}
Austin PC, Harrell FE, {van Klaveren} D. Graphical calibration curves and the
  integrated calibration index ({ICI}) for survival models. {\it Statistics in
  Medicine.} 2020\string;39(21)\string:2714--2742.
\newblock \href {\doibase 10.1002/sim.8570} {doi: 10.1002/sim.8570}

\bibitem{brier1950verification}
Brier GW. Verification of forecasts expressed in terms of probability. {\it
  Monthly Weather Review.} 1950\string;78(1)\string:1--3.

\bibitem{graf1999assessment}
Graf E, Schmoor C, Sauerbrei W, Schumacher M. Assessment and comparison of
  prognostic classification schemes for survival data. {\it Statistics in
  Medicine.} 1999\string;18(17-18)\string:2529--2545.

\bibitem{schemper2000predictive}
Schemper M, Henderson R. Predictive accuracy and explained variation in Cox
  regression. {\it Biometrics.} 2000\string;56(1)\string:249--255.

\bibitem{lusa2007estimation}
Lusa L, Miceli R, Mariani L. Estimation of predictive accuracy in survival
  analysis using R and S-PLUS. {\it Computer Methods and Programs in
  Biomedicine.} 2007\string;87(2)\string:132--137.

\bibitem{stare2011measure}
Stare J, {Pohar Perme} M, Henderson R. A measure of explained variation for
  event history data. {\it Biometrics.} 2011\string;67(3)\string:750--759.

\bibitem{li2019prediction}
Li G, Wang X. Prediction accuracy measures for a nonlinear model and for
  right-censored time-to-event data. {\it Journal of the American Statistical
  Association.} 2019\string;114(528)\string:1815--1825.
\newblock \href {\doibase 10.1080/01621459.2018.1515079} {doi:
  10.1080/01621459.2018.1515079}

\bibitem{park2021review}
Park SY, Park JE, Kim H, Park SH. Review of statistical methods for evaluating
  the performance of survival or other time-to-event prediction models (from
  conventional to deep learning approaches). {\it Korean Journal of Radiology.}
  2021\string;22(10)\string:1697--1707.
\newblock \href {\doibase 10.3348/kjr.2021.0223} {doi: 10.3348/kjr.2021.0223}

\bibitem{hartman2023cindex}
Hartman N, Kim S, He K, Kalbfleisch JD. Pitfalls of the concordance index for
  survival outcomes. {\it Statistics in Medicine.}
  2023\string;42(13)\string:2179--2190.

\bibitem{rahman2017review}
Rahman MS, Ambler G, Choodari-Oskooei B, Omar RZ. Review and evaluation of
  performance measures for survival prediction models in external validation
  settings. {\it BMC Medical Research Methodology.}
  2017\string;17(1)\string:60.

\bibitem{cabot2023evaluating}
Cabot JH, Ross EG. Evaluating prediction model performance. {\it Surgery.}
  2023\string;174(3)\string:723--726.

\bibitem{steyerberg2010assessing}
Steyerberg EW, Vickers AJ, Cook NR, et al. Assessing the performance of
  prediction models: a framework for traditional and novel measures. {\it
  Epidemiology.} 2010\string;21(1)\string:128--138.

\bibitem{collins2024evaluation}
Collins GS, Dhiman P, Ma J, et al. Evaluation of clinical prediction models
  (part 1): from development to external validation. {\it BMJ.}
  2024\string;384\string:e074819.
\newblock \href {\doibase 10.1136/bmj-2023-074819} {doi:
  10.1136/bmj-2023-074819}

\bibitem{survival-book}
Therneau TM, Grambsch PM. {\it Modeling Survival Data: Extending the {C}ox
  Model}.
\newblock New York: Springer, 2000

\bibitem{mogensen2012evaluating}
Mogensen UB, Ishwaran H, Gerds TA. Evaluating random forests for survival
  analysis using prediction error curves. {\it Journal of Statistical
  Software.} 2012\string;50(11)\string:1--23.
\newblock \href {\doibase 10.18637/jss.v050.i11} {doi: 10.18637/jss.v050.i11}

\bibitem{zhou2023survmetrics}
Zhou H, Wang H, Wang S, Zou Y. {SurvMetrics}: An {R} package for Predictive
  Evaluation Metrics in Survival Analysis. {\it The R Journal.}
  2022\string;14(4)\string:252--263.
\newblock \href {\doibase 10.32614/RJ-2023-009} {doi: 10.32614/RJ-2023-009}

\bibitem{blanche2013estimating}
Blanche P, Dartigues JF, Jacqmin-Gadda H. Estimating and comparing
  time-dependent areas under receiver operating characteristic curves for
  censored event times with competing risks. {\it Statistics in Medicine.}
  2013\string;32(30)\string:5381--5397.

\bibitem{PAmeasures2026}
Zhu T, Zhuang Z, Su W, Dai X, Wang X, Li G. {PAmeasures}: Performance
  Assessment for Continuous and Survival Outcomes. R package;  2026.
\newblock Version 2.0.0

\bibitem{li2018simple}
Li L, Greene T, Hu B. A simple method to estimate the time-dependent receiver
  operating characteristic curve and the area under the curve with right
  censored data. {\it Statistical Methods in Medical Research.}
  2018\string;27(8)\string:2264--2278.
\newblock \href {\doibase 10.1177/0962280216680239} {doi:
  10.1177/0962280216680239}

\bibitem{gail2005criteria}
Gail MH, Pfeiffer RM. On criteria for evaluating models of absolute risk. {\it
  Biostatistics.} 2005\string;6(2)\string:227--239.

\bibitem{zhuang2025time}
Zhuang Z, Su W, Kawaguchi E, Li G. Time-Dependent Pseudo $R^2$ for Assessing
  Predictive Performance in Competing Risks Data. {\it arXiv preprint
  arXiv:2507.15040.} 2025.

\bibitem{wolbers2014concordance}
Wolbers M, Blanche P, Koller MT, Witteman JC, Gerds TA. Concordance for
  prognostic models with competing risks. {\it Biostatistics.}
  2014\string;15(3)\string:526--539.

\bibitem{wu2018quantifying}
Wu C, Li L. Quantifying and estimating the predictive accuracy for censored
  time-to-event data with competing risks. {\it Statistics in Medicine.}
  2018\string;37(21)\string:3106--3124.

\bibitem{austin2022competing}
Austin PC, Putter H, Giardiello D, {van Klaveren} D. Graphical calibration
  curves and the integrated calibration index ({ICI}) for competing risk
  models. {\it Diagnostic and Prognostic Research.} 2022\string;6(1)\string:2.
\newblock \href {\doibase 10.1186/s41512-021-00114-6} {doi:
  10.1186/s41512-021-00114-6}

\bibitem{stute1984asymptotic}
Stute W. Asymptotic Normality of Nearest Neighbor Regression Function
  Estimates. {\it The Annals of Statistics.} 1984\string;12(3)\string:917--926.
\newblock \href {\doibase 10.1214/aos/1176346711} {doi: 10.1214/aos/1176346711}

\bibitem{aalen1978empirical}
Aalen OO, Johansen S. An Empirical Transition Matrix for Non-homogeneous
  {Markov} Chains Based on Censored Observations. {\it Scandinavian Journal of
  Statistics.} 1978\string;5(3)\string:141--150.

\bibitem{prentice1986case}
Prentice RL. A case-cohort design for epidemiologic cohort studies and disease
  prevention trials. {\it Biometrika.} 1986\string;73(1)\string:1--11.

\bibitem{langholz1996risk}
Langholz B, Goldstein L. Risk set sampling in epidemiologic cohort studies.
  {\it Statistical Science.} 1996\string;11(1)\string:35--53.
\newblock \href {\doibase 10.1214/ss/1032209663} {doi: 10.1214/ss/1032209663}

\bibitem{langholz1994sampling}
Langholz B, Clayton D. Sampling strategies in nested case-control studies. {\it
  Environmental Health Perspectives.} 1994\string;102(suppl 8)\string:47--51.

\bibitem{sharp2014review}
Sharp SJ, Poulaliou M, Thompson SG, White IR, Wood AM. A review of published
  analyses of case-cohort studies and recommendations for future reporting.
  {\it PLOS ONE.} 2014\string;9(6)\string:e101176.

\bibitem{ganna2012risk}
Ganna A, Reilly M, {de Faire} U, Pedersen N, Magnusson P, Ingelsson E. Risk
  prediction measures for case-cohort and nested case-control designs: an
  application to cardiovascular disease. {\it American Journal of
  Epidemiology.} 2012\string;175(7)\string:715--724.

\bibitem{dickson1989prognosis}
Dickson ER, Grambsch PM, Fleming TR, Fisher LD, Langworthy A. Prognosis in
  primary biliary cirrhosis: model for decision making. {\it Hepatology.}
  1989\string;10(1)\string:1--7.

\bibitem{survival-package}
Therneau TM. {\it A Package for Survival Analysis in {R}}. ; :  2024.
\newblock R package version 3.8-3.

\bibitem{zhang2021prediction}
Zhang F, Huang X, Fan C. Prediction accuracy measures for time-to-event models
  with left-truncated and right-censored data. {\it Journal of Statistical
  Computation and Simulation.} 2021\string;91(13)\string:2764--2779.

\bibitem{lee2021empirical}
Lee M, Zeleniuch-Jacquotte A, Liu M. Empirical evaluation of sub-cohort
  sampling designs for risk prediction modeling. {\it Journal of Applied
  Statistics.} 2021\string;48(8)\string:1374--1401.

\bibitem{breslow2007weighted}
Breslow NE, Wellner JA. Weighted likelihood for semiparametric models and
  two-phase stratified samples, with application to {Cox} regression. {\it
  Scandinavian Journal of Statistics.} 2007\string;34(1)\string:86--102.
\newblock \href {\doibase 10.1111/j.1467-9469.2006.00523.x} {doi:
  10.1111/j.1467-9469.2006.00523.x}

\bibitem{samuelsen1997pseudolikelihood}
Samuelsen SO. A pseudolikelihood approach to analysis of nested case-control
  studies. {\it Biometrika.} 1997\string;84(2)\string:379--394.
\newblock \href {\doibase 10.1093/biomet/84.2.379} {doi:
  10.1093/biomet/84.2.379}

\end{thebibliography}
\end{document}